\documentclass[pdflatex,iicol,sn-basic,Numbered]{sn-jnl}

\usepackage{graphicx}%
\usepackage{multirow}%
\usepackage{amsmath,amssymb,amsfonts}%
\usepackage{amsthm}%
\usepackage{mathrsfs}%
\usepackage[title]{appendix}%
\usepackage{xcolor}%
\usepackage{textcomp}%
\usepackage{manyfoot}%
\usepackage{booktabs}%
\usepackage{algorithm}%
\usepackage{algorithmicx}%
\usepackage{algpseudocode}%
\usepackage{listings}%
\usepackage{subcaption}
\usepackage{tabularx}
\usepackage{booktabs}

\lstdefinelanguage{json}{
	frame=single,
	showstringspaces=false,
	tabsize=1,
	breaklines=true,
	breakautoindent=true,
	breakindent=7pt,
	columns=fullflexible,
	breakatwhitespace=true,
	captionpos=b,
	lineskip=-2pt,
	basicstyle=\ttfamily\footnotesize,
	sensitive=true
}

\begin{document}

\title[A Multi-Source Data Set of Bilingual Cybersecurity News Articles with LLM-Extracted Named Entities]{Bless Me, for I Have OSINT: A Multi-Source Data Set of Bilingual Cybersecurity News Articles with LLM-Extracted Named Entities}


\author*[1]{\fnm{Max} \sur{Landauer}}
\email{max.landauer@ait.ac.at}

\author[1]{\fnm{Elisabeth} \sur{Woisetschl\"{a}ger}}
\email{elisabeth.woisetschlaeger@ait.ac.at}

\author[1]{\fnm{Peter} \sur{Leitmann}}
\email{peter.leitmann@ait.ac.at}

\author[1]{\fnm{Lukas} \sur{Linauer}}
\email{lukas.linauer@ait.ac.at}

\author[1]{\fnm{Benjamin} \sur{Akhras}}
\email{benjamin.akhras@ait.ac.at}

\author[1]{\fnm{Florian} \sur{Skopik}}
\email{florian.skopik@ait.ac.at}

\author[1]{\fnm{Markus} \sur{Wurzenberger}}
\email{markus.wurzenberger@ait.ac.at}

\affil*[1]{
	\orgname{AIT Austrian Institute of Technology},
	\orgaddress{
		\street{Giefinggasse 4},
		\city{Vienna},
		\postcode{1210},
		\country{Austria}
	}
}


\abstract{Open-Source Intelligence (OSINT) provides valuable insights for cybersecurity analysis, but the growing volume of data, redundant information, and complex domain-specific content make manual processing time-consuming and error-prone. Recent advances in Natural Language Processing (NLP) offer promising approaches to address these challenges, in particular, through automated information extraction, grouping, and summarization of the largely unstructured textual data. However, research in this area is constrained by the limited availability of suitable public data sets, particularly those covering diverse data sources and extended observation periods. To address this gap, we introduce AIT OSINT 2025, a publicly available data set comprising 55,746 German- and English-language news articles collected from 117 Rich Site Summary (RSS) feeds over a period of one year. In addition to article content and metadata, the data set provides language labels, extracted Indicators of Compromise (IoCs), and named entities identified by three distinct Large Language Models (LLMs). Our comparison of the models reveals an average agreement of 95.8\% on entity type classification for jointly identified entities as well as 70.5\% on the overall entity identification and classification for the model pair with the highest similarity. We further demonstrate the potential of the data set through illustrative analyses of vulnerability news coverage, geographical distributions, article clustering, entity co-occurrences, and temporal bursts.}

\keywords{open-source intelligence, cybersecurity news, named entity recognition, cyber threat intelligence, natural language processing}



\maketitle

\section{Introduction}\label{sec1}

Open-Source Intelligence (OSINT) is traditionally understood as the systematic collection and analysis of publicly available information to derive actionable intelligence for decision-making. While this fundamental concept has remained largely unchanged, the widespread adoption of the Internet and advances in Artificial Intelligence (AI) have substantially transformed OSINT practices. For example, traditional manual analysis of newspapers and radio broadcasts has shifted to the automated collection and AI-assisted analysis of security blogs, social media, and Rich Site Summary (RSS) news feeds~\cite{williams2018defining,rahman2025art}.

Cybersecurity particularly benefits from publicly available Cyber Threat Intelligence (CTI), an important application of OSINT that provides timely insights into emerging threats, ongoing attack campaigns, as well as adversaries and their capabilities. This intelligence is especially valuable to Security Operations Centers (SOCs), which use it alongside other OSINT to monitor emerging threats, identify and mitigate vulnerabilities in networks and systems, and conduct proactive threat hunting~\cite{rahman2025art,gao2024threatkg,habibzadeh2026large,srinivas2025ai}.

Critically, OSINT is typically disseminated in heterogeneous and largely unstructured formats intended primarily for human readers, which makes automated processing challenging~\cite{habibzadeh2026large,skopik2024application}. Although basic techniques such as regular expressions can extract individual Indicators of Compromise (IoCs), including malware signatures and malicious IP addresses, these approaches are usually insufficient to capture the broader threat context, which requires understanding relationships between entities and events as well as combining information distributed throughout the text~\cite{gao2024threatkg}. Consequently, analyzing OSINT still requires substantial manual effort from cybersecurity analysts, making the process time-consuming, resource-intensive, and prone to errors~\cite{skopik2024application,lange2024annoctr}. Given the growing volume of information available online~\cite{habibzadeh2026large,rahman2025art}, this reliance on manual analysis increases the risk of overlooking relevant intelligence, potentially delaying threat detection and exposing organizations to security incidents with substantial financial or reputational consequences.

Recent advances in Natural Language Processing (NLP), particularly Large Language Models (LLMs), offer promising solutions to these challenges by enabling automated semantic analysis and processing of unstructured text. These techniques can reduce the workload of SOC analysts, allowing them to focus on supervision and validation rather than manual information processing~\cite{habibzadeh2026large}. Thereby, a particularly relevant capability for cybersecurity applications is Named Entity Recognition (NER), as it enables the automatic identification and classification of general or domain-specific entities within text~\cite{li2020survey,shafee2025evaluation}. Approaches leveraging NLP and NER have been previously widely applied in OSINT research for tasks such as report filtering~\cite{hamzic2025cybersecurity}, clustering~\cite{browne2024systematic,sufi2025mathematical}, and summarization~\cite{peng2024ctisum,skopik2024application}, to facilitate efficient information consumption by analysts. Further applications of NLP in OSINT include the analysis of historical incident reports and prediction of emerging topics~\cite{saeed2021automated,saeed2022framework,srinivas2025ai}, investigation of media bias~\cite{sufi2025new}, construction of cybersecurity knowledge graphs~\cite{cheng2025ctinexus}, and training or fine-tuning of language models~\cite{satyapanich2020casie}.

Despite these advances, the practical application of NLP for OSINT analysis remains challenging due to fragmented and incomplete information as well as the highly domain-specific and continuously evolving terminology used in cybersecurity~\cite{peng2024ctisum,cheng2025ctinexus}. A major obstacle to research in this area is the limited availability of publicly accessible data sets suitable for developing and evaluating OSINT analysis approaches~\cite{peng2024ctisum}. Existing data collections often provide only metadata or summaries rather than full article texts~\cite{yilmaz2025notifycyber,sufi2025new}, contain relatively few records~\cite{hamzic2025cybersecurity,aptnotes}, draw from a limited number of sources~\cite{lange2024annoctr,yilmaz2025notifycyber}, or focus primarily on technical CTI reports rather than broader cybersecurity news~\cite{gao2024threatkg,cheng2025ctinexus}. Researchers have also emphasized the need for more linguistically and culturally diverse data sets to support more generalizable findings and mitigate potential biases associated with the predominance of English-language sources~\cite{rahman2025art,sufi2025new}. A further consequence of the limited availability of suitable benchmark data sets is that many studies resort to privately collected data~\cite{liao2016acing,caballero2023rise,saeed2021automated}, hindering the reproducibility of their results. 
Moreover, collecting cybersecurity news articles is challenging, as it requires continuously monitoring live feeds over extended periods to obtain sufficiently large data sets and capture developments in the evolving threat landscape~\cite{skopik2024application,cheng2025ctinexus,lange2024annoctr,caballero2023rise}.

To alleviate this situation, we introduce a new data set named \textit{AIT OSINT 2025} that we publish alongside this paper\footnote{\url{https://doi.org/10.5281/zenodo.23397185}}. The data set comprises 55,746 news articles continuously collected over a 12-month period from 117 distinct public RSS feeds. This data set builds on our previous works~\cite{skopik2024application,woisetschlager2025sc4osint,hamzic2025cybersecurity}, which present smaller data sets that we use to evaluate NLP approaches for tasks such as news filtering, clustering, and summarization. Compared with these earlier collections, the new data set covers a substantially longer observation period and incorporates a revised NLP-based enrichment pipeline. We summarize our contributions as follows.

\begin{itemize}
	\item A new OSINT data set comprising cybersecurity news articles from multiple sources in German and English,
	\item a comparative analysis of named entities extracted from the articles using three distinct LLMs, and
	\item an illustrative analysis of cybersecurity threats and trends to demonstrate the potential applications of the data set.
\end{itemize}

The remainder of the paper is structured as follows. Section~\ref{related} reviews existing OSINT data sets. Section~\ref{generation} describes the collection and generation of our data set. Section~\ref{characteristics} presents an overview of the main data set characteristics. Section \ref{ner} analyzes the consistency of named entities extracted using different LLMs. Section~\ref{analysis} demonstrates how insights into cybersecurity threats and trends can be derived from the data. We discuss the implications of our findings and limitations of the data set in Sect.~\ref{discussion}. Finally, Sect.~\ref{conclusion} concludes the paper.

\section{Background \& Related Work} \label{related}

\begin{table*}[t]
	\centering
	\caption{Comparison of publicly available OSINT and CTI datasets}
	\label{tab:osint-collections}
	\footnotesize
	\setlength{\tabcolsep}{3pt}
	\begin{tabularx}{\textwidth}{>{\raggedright\arraybackslash}p{4.1cm}>{\raggedright\arraybackslash}p{1.6cm}llrr>{\raggedright\arraybackslash}X}
		\toprule
		\textbf{Data set} & \textbf{Content} & \textbf{Format} & \textbf{Time Coverage} & \textbf{Sources} & \textbf{Items} & \textbf{Enrichment} \\
		\midrule
		\textbf{AIT OSINT 2025} (ours) & News & JSON & 01/2025--12/2025 & 117 & 55,746 & NER (LLM), IoCs \\ 
		AIT OSINT Summer2024 \cite{skopik2024application,woisetschlager2025sc4osint} & News & JSON & 05/2024--07/2024 & 110 & 12,001 & NER (Flair), wordlist, IoCs \\ 
		CASIE \cite{satyapanich2020casie} & News & JSON & 01/2017--02/2019 & 316 & 1,000 & Manual NER annotations \\ 
		Cybersecurity News Articles \cite{ahmed2021cybersecurity} & News & XLSX & 02/2012--08/2021 & 1 & 3,742 & Manual attack labels \\ 
		CyberSecNews DE/EN \cite{hamzic2025cybersecurity} & News & JSON & 07/2014--04/2025 & 73 & 457 & Manual relevance labels \\ 
		Notify Cyber \cite{yilmaz2025notifycyber} & News, CVEs & JSON & 03/2023--10/2025 & 8 & 91,998 & LLM-generated summaries \\ 
		CyberNews \cite{sufi2025new,sufi2025mathematical} & News Links & XLSX & 10/2023--12/2024 & 144 & 9,261 & LLM-generated attack labels \\ 
		AnnoCTR \cite{lange2024annoctr} & CTI & JSON & 03/2013--02/2022 & 5 & 400 & Manual NER (120 items) \\ 
		CTISum \cite{peng2024ctisum} & CTI & CSV & 2016--2025 & - & 1,345 & LLM-generated summaries \\
		CyberMonitor \cite{cybermonitor} & CTI & PDF & 08/2008--07/2024 & 310 & 1,582 & Metadata \\ 
		APTnotes \cite{aptnotes} & CTI Links & PDF & 12/2006--07/2024 & 185 & 689 & Metadata \\
		CTI-Crawler \cite{gao2024threatkg,cheng2025ctinexus} & CTI, Encyclopedias & HTML & 11/2000--09/2025 & 35 & 129,356 & None \\ 
		\bottomrule
	\end{tabularx}
\end{table*}

Researchers investigating or evaluating OSINT and CTI data typically rely on either existing publicly available data sets or private collections assembled specifically for their research. Several studies adopt the latter approach, for example, Liao et al.~\cite{liao2016acing} collect more than 71,000 articles from 45 security blogs to evaluate the extraction of Indicators of Compromise (IoCs), Caballero et al.~\cite{caballero2023rise} develop an open-source IoC collection tool and use it to gather 472,000 reports from RSS feeds and social networks, and Saeed et al.~\cite{saeed2021automated} collect approximately 30,000 articles from 20 cybersecurity websites to predict the popularity of news articles. Although these collections originate from publicly accessible sources, to the best of our knowledge, there are no publicly accessible data sets corresponding to these research activities. Unfortunately, the practice of relying on private data sets limits the reproducibility of reported results and hinders comparisons with alternative approaches. Furthermore, assembling comparable data sets can require months or years of continuous collection \cite{caballero2023rise}, making it time-consuming for other researchers to reproduce collections of similar coverage. This section therefore focuses on publicly available data sets introduced in scientific publications as well as public repositories not directly associated with a scientific publication.

Table~\ref{tab:osint-collections} provides an overview of the publicly available data sets identified in our review. For each data set, we report several relevant characteristics, including the number and format of available records, the collection period, the number of distinct sources, and the availability of additional enrichment, such as entities extracted using LLMs or manual annotations. We divide the reviewed collections into two categories, although the boundaries between them are not always clearly defined: (i) CTI reports, which provide detailed technical analyses of cyber threats, including adversary tactics, techniques, and procedures (TTPs), and often contain formatted text, figures, and tables; and (ii) cybersecurity news articles, which typically provide shorter and primarily textual statements of recent incidents intended for a broader audience. The following discussion is structured around these two categories.

\textbf{CTI Reports.} Several authors have compiled archives of technical reports from professional CTI providers, cybersecurity blogs, and threat encyclopedias. The largest data set identified in our review was assembled using CTI-Crawler~\cite{cheng2025ctinexus,gao2024threatkg} and comprises 101,512 web pages containing CTI reports and 27,844 entries from threat encyclopedias, collected from 35 source directories. The available files preserve the original HTML content, requiring additional preprocessing to extract relevant information for downstream text analysis. The authors demonstrate the utility of this collection by constructing a cybersecurity knowledge graph that can adapt to the evolving threat landscape. APTnotes~\cite{aptnotes} and CyberMonitor~\cite{cybermonitor} are publicly available repositories of technical threat reports provided as PDF documents, which similarly require preprocessing to extract textual content before further analysis.

While the aforementioned data sets primarily provide the collected documents, several other collections include additional annotations or derived information. AnnoCTR~\cite{lange2024annoctr} comprises 400 full-text reports from CTI providers, of which 120 have been annotated by a domain expert with both general entity types, such as organizations, locations, and dates, as well as cybersecurity-specific types, such as attack techniques, threat actor groups, and tools. CTISum~\cite{peng2024ctisum}, in contrast, focuses on document summarization and provides extracted CTI report texts paired with reference summaries for both general CTI summarization and attack-process summarization; these annotations have been validated through expert review. Since manual annotation and validation require substantial effort, such enriched data sets are typically considerably smaller than large-scale collections such as CTI-Crawler.

\textbf{Cybersecurity News.} Among publicly released collections of security-relevant news, the available document representations differ considerably. CASIE~\cite{satyapanich2020casie} contains full-text and manually labeled cybersecurity news articles. The annotations are specifically crafted to evaluate approaches for named entity recognition in the cybersecurity domain and involve entity types related to cyber attacks, including attack capabilities, vulnerabilities, organizations, victims, financial damage, etc. The Cybersecurity News Article Dataset~\cite{ahmed2021cybersecurity} also comprises full-text articles from a single publisher and has been annotated by specialists with consensus-based labels on threat types. In contrast, CyberNews~\cite{sufi2025new,sufi2025mathematical} consists of news article titles and LLM-generated attributes such as attack types and affected industries, but only provides links to the original articles rather than their full texts. The authors demonstrate the usefulness of the data set for investigation of media bias, clusters, and temporal trends in cybersecurity reporting. Notify Cyber~\cite{yilmaz2025notifycyber} combines cybersecurity news with Common Vulnerabilities and Exposures (CVE). The entries in the data set only contain a link to the original article rather than its full text, but instead include an LLM-generated summary of the article. 

CyberSecNews DE/EN~\cite{hamzic2025cybersecurity} provides a small data set of German- and English-language news articles covering both general and cybersecurity-related topics. The articles have been manually annotated by multiple domain experts to evaluate automated approaches for cybersecurity relevance classification. AIT OSINT Summer2024~\cite{skopik2024application,woisetschlager2025sc4osint} is another bilingual collection of news articles gathered from security-related RSS feeds. This data set has been enriched with automatically extracted named entities, keywords, and IoCs.

\textbf{Positioning of AIT OSINT 2025.} Against the state of the art presented in Table~\ref{tab:osint-collections}, our new data set exhibits a specific combination of characteristics that makes it valuable for various applications in the OSINT research domain. First, it provides a large-scale collection of cybersecurity news that complements large CTI data sets, such as CTI-Crawler~\cite{gao2024threatkg,cheng2025ctinexus}. Even though Notify Cyber \cite{yilmaz2025notifycyber} has a higher volume of data, the vast majority (87.3\%) of them stem from a CVE database, leaving only 11,664 items from sources related to cybersecurity news. Second, the data set contains the original full-text of the news articles rather than only derived metadata \cite{cybermonitor,yilmaz2025notifycyber}, links to external sources \cite{sufi2025new,sufi2025mathematical,aptnotes}, or file formats that require pre-processing \cite{gao2024threatkg,cheng2025ctinexus}. Third, the collection of our data set took place through a continuous monitoring of a clearly bounded calendar-year collection rather than a selection or a subset thereof \cite{satyapanich2020casie}, which supports the temporal analysis of an evolving threat landscape \cite{cheng2025ctinexus,lange2024annoctr}. Fourth, our collection of articles from multi-national sources covering two languages enables evaluations that account for cultural and location-specific aspects \cite{rahman2025art,sufi2025new}. Finally, we emphasize that the AIT OSINT 2025 goes beyond our earlier data sets, CyberSecNews DE/EN~\cite{hamzic2025cybersecurity} and AIT OSINT Summer2024~\cite{skopik2024application,woisetschlager2025sc4osint}, both in terms of data volume and annotation methodology. In particular, it leverages multiple LLMs for NER, in contrast to the Flair-based approach employed in AIT OSINT Summer2024.

\section{Generation of the Data Set} \label{generation}

This section describes the generation of AIT OSINT 2025, including the selection of data sources, the collection and representation of news articles, and their automated enrichment.

\subsection{Data Sources and Structure} \label{osint}

We first describe the selection and geographical distribution of the RSS feeds used as data sources and subsequently outline the format of the news articles that constitute the data set.

\subsubsection{RSS Feed Selection} \label{rss}

\begin{figure}[t]
	\centering
	\begin{subfigure}[t]{\columnwidth}
		\centering
		\includegraphics[width=\linewidth]{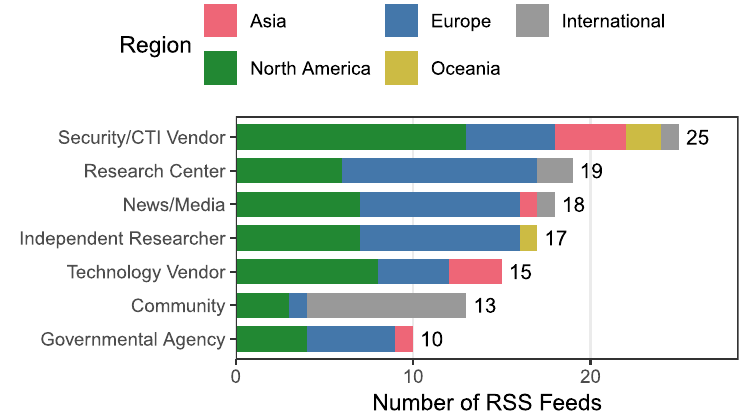}
		\caption{Distribution across source categories and regions.}
		\label{fig:sourcetypes}
	\end{subfigure}
	\par
	\vspace{0.25cm}
	\begin{subfigure}[t]{\columnwidth}
		\centering
		\includegraphics[width=\linewidth]{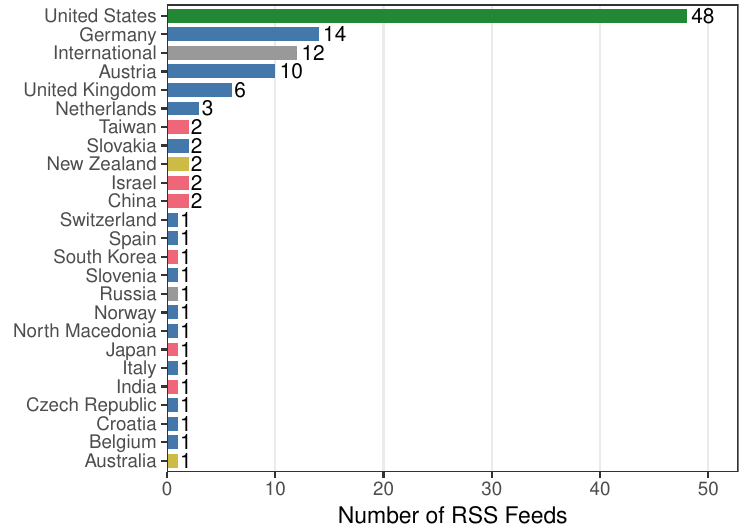}
		\caption{Geographical distribution by country of origin.}
		\label{fig:sourcecountries}
	\end{subfigure}
	\caption{Composition of the 117 selected RSS feeds.}
	\label{fig:feeds}
\end{figure}

The selection of information sources significantly influences the thematic coverage, diversity, and potential biases of the resulting data set. To ensure that our source selection reflects the practical needs of cybersecurity experts, we consulted the Austrian Computer Emergency Response Team (CERT.at\footnote{\url{https://www.cert.at/}}), which provided a list of 117 RSS feeds that they currently monitor or intend to monitor as part of their activities.

Our analysis reveals that the provided RSS feeds represent a diverse range of information sources from multiple countries and continents. To characterize this diversity, we classify the sources into seven categories: (i) security and CTI vendors (e.g., Tripwire\footnote{\url{https://www.tripwire.com}}), (ii) research centers (e.g., Zero Science Lab\footnote{\url{https://www.zeroscience.mk}}), (iii) news and media organizations (e.g., Security Affairs\footnote{\url{https://securityaffairs.com/}}), (iv) independent researchers and cybersecurity experts (e.g., Brian Krebs\footnote{\url{https://krebsonsecurity.com/}}), (v) technology vendors (e.g., Microsoft\footnote{\url{https://msrc-blog.microsoft.com/}}), (vi) online communities (e.g., Reddit\footnote{\url{https://www.reddit.com/r/netsec/}}), and (vii) governmental agencies (e.g., the US-CERT\footnote{\url{https://us-cert.cisa.gov/}}). Figure~\ref{fig:sourcetypes} illustrates the distribution of sources across these categories, with colors indicating their geographical origin or primary regional association. The figure also shows a relatively balanced distribution between the two main contributing regions, Europe and North America. Online communities, in contrast, generally have an international scope and cannot be conclusively assigned to a specific country or region.

Figure~\ref{fig:sourcecountries} provides a more detailed breakdown by country, revealing that the United States accounts for the largest number of sources (48), followed by Germany (14) and Austria (10). Given that the source list was provided by an Austrian agency, we acknowledge that Austrian sources, and potentially also German sources due to geographical, cultural, and linguistic proximity, are overrepresented in the selection of our data sources. At the regional level, the distribution is relatively balanced between North America (48 sources) and Europe (45 sources); however, Asia (9 sources) and Oceania (3 sources) are comparatively less represented in our data set.

\subsubsection{Data Format} \label{format}

\begin{table}[t]
	\centering
	\footnotesize
	\caption{Available fields in news article records}
	\label{tab:structure}
	\setlength{\tabcolsep}{3pt}
	\begin{tabular}{lp{3.5cm}l}
		\toprule
		Attribute & Description & Format\\ 
		\midrule
		id& Identifier of the news article &UUID \\
		published& Date and time of publication  &Timestamp\\
		author&  Author of the news article & String\\
		title& Title of the news article &String\\
		language &Language of the news article&String\\
		link& Weblink to news article &URL\\
		content& Content of news article & String\\
		hash& SHA-256 of author, title, and link & SHA-256\\
		osint\_source\_id& Source identifier&UUID\\
		osint\_source\_url& Source URL &URL\\
		tags& IoCs and LLM-extracted entities  & JSON\\
		\bottomrule
	\end{tabular}
\end{table}

\begin{figure}[t]
\centering
\begin{minipage}{0.95\linewidth}
\begin{lstlisting}[language=json]
{
  "id": "7b885a37-8353-4aa6-907d-a1acbf678ded",
  "published": "2025-03-26T10:58:47+00:00",
  "author": "Zeljka Zorz",
  "title": "Google fixes exploited Chrome sandbox bypass zero-day (CVE-2025-2783)",
  "language": "en",
  "link": "https://www.helpnetsecurity.com/2025/03/26/ google-fixes-exploited-chrome-sandbox-bypass- zero-day-cve-2025-2783/",
  "content": "Google fixes exploited Chrome sandbox bypass zero-day (CVE-2025-2783)\nGoogle is in the process of rolling out Chrome v134.0.6998.178 to Windows users to fix CVE-2025-2783, a zero-day vulnerability that allowed attackers to to bypass Chrome sandbox protections.\nThe vulnerability was flagged by Kaspersky researchers, who discovered it being exploited by a suspected state-sponsored APT group to target media outlets and educational institutions in Russia.\nAbout CVE-2025-2783\nGoogle explains the source of the flaw thus: 'Incorrect handle provided in unspecified circumstances in Mojo on Windows.' (Mojo is Chromium's inter-process communication framework.)\nResearchers Igor Kuznetsov and Boris Larin say that the cause of CVE-2025-2783 was 'a logical error at the intersection of Google Chrome's sandbox and the Windows operating system,' and that it initially left them scratching their heads ...",
  "hash": "b286e269d0c654599f3524d428dd16c...",
  "osint_source_id": "7325b72f-3b07-42f9-bef4-72cd1f48529b",
  "osint_source_url": "https://www.helpnetsecurity.com/feed",
  "tags": {
    "ioc": {
      "CVE-2025-2783": "cves"
    },
    "qwen3.6-35B-A3B": {
      "Google": "ORG",
      "Chrome": "PRODUCT",
      "Windows": "PRODUCT",
      "Boris Larin": "PER",
      "Igor Kuznetsov": "PER",
      "Kaspersky": "ORG",
      "Russia": "GPE",
      ...
    },
    ...
  }
}
\end{lstlisting}
\end{minipage}
\caption{Example JSON record illustrating the structure and extracted annotations of a news article.}
\label{fig:json-example}
\end{figure}

RSS feeds provide structured news articles in XML format, which we capture and transform into JSON-formatted objects. During this process, we extract relevant information from the original XML entries and supplement it with additional attributes. We distinguish three categories of attributes based on how they are obtained. (i) \textit{Direct attributes}. The original XML entries contain structured fields such as the title, author, publication timestamp, and content of each article, which we retain in the resulting JSON representation. (ii) \textit{Derived attributes}. We additionally store the URL of the original article and its source feed, compute a SHA-256 hash from the combination of author, title, and article URL, and assign unique identifiers to each news article and its source. (iii) \textit{Enriched attributes}. Through automated analysis, we annotate each article with language identifiers as well as a structured collection of extracted named entities and IoCs. The corresponding enrichment procedures are described in Section~\ref{enrichment}.

Table~\ref{tab:structure} summarizes the attributes and their corresponding data types in the JSON representation of each news article. Figure~\ref{fig:json-example} illustrates this structure using an example from our data set. The article content consists of unstructured text describing the discovery and mitigation of a software vulnerability, which is representative of how cybersecurity information is typically presented in the collected news articles.

\subsection{Data Collection} \label{collection}

We use the open-source platform Taranis AI\footnote{\url{https://taranis.ai/}} to collect and process the data. The platform provides various modules for collecting, processing, analyzing, and sharing threat intelligence. For the generation of AIT OSINT 2025, we primarily employ its collectors, which retrieve news articles from the configured RSS feeds and store them in an internal database.

We configured the Taranis AI collectors to retrieve news articles at regular eight-hour intervals. Although we observed no interruptions of the platform during the collection period from January 1, 2025, to December 31, 2025, we identified two potential limitations affecting data completeness. First, some RSS feeds were temporarily unavailable during individual collection intervals, preventing articles from being retrieved at those times. However, as articles typically remain accessible through the feeds for some time, they could generally be retrieved during subsequent collection intervals. Second, the collectors could retrieve a maximum of 42 items per source and interval, potentially causing additional items to be missed. To assess the impact of this limitation, we retrospectively analyzed the number of collected articles published within each eight-hour interval. The results indicate that this limit effectively only affected a single source (\textit{heise.de}) due to its particularly high publication frequency.

To reduce the risk of data loss due to technical issues, collected articles were temporarily stored in an internal queue within Taranis AI, and all items captured within the preceding 48 hours were exported every 24 hours. Due to the overlap between consecutive export windows, many articles were stored multiple times in the exported data. These duplicates were removed after the collection period based on the SHA-256 hash computed from each article's author, title, and URL, as described in Section~\ref{format}. We further manually reviewed the collected data and removed invalid entries containing error messages from temporarily unavailable sources rather than actual news content. Additionally, we excluded daily news summaries, as they merely aggregate information from previously published articles without providing substantial new content, as well as articles from arXiv, which primarily consist of academic publications rather than news reporting. Although Taranis AI supports source-specific filtering rules to exclude irrelevant content during collection, we deliberately disabled these filters to avoid inadvertently omitting relevant articles and preserve the diversity of the resulting data set.

\subsection{Data Enrichment} \label{enrichment}

We apply automated analysis techniques to enrich the collected news articles with named entities, language annotations, and IoCs. The following sections describe each of these enrichment procedures in detail.

\subsubsection{Named Entity Extraction} \label{extraction}

Named Entity Recognition (NER) aims to identify and classify entities in unstructured text, facilitating tasks such as retrieving relevant articles and grouping related information~\cite{li2020survey,shafee2025evaluation,skopik2024application}. In the context of OSINT, these entities may belong to general categories or cybersecurity-specific types, such as threat actors, attack types, and vulnerabilities~\cite{lange2024annoctr}. For the enrichment of our data set, we consider the following five entity types based on an adaptation of the established CoNLL-2003 NER classification scheme~\cite{sang2003introduction}: (i) Products (PRODUCT), including named products, branded services, and platforms such as hardware devices, software, and applications; (ii) Organizations (ORG), including named companies, institutions, agencies, and governmental bodies; (iii) Persons (PER), comprising named individuals but excluding generic roles and groups; (iv) Geopolitical Entities (GPE), covering countries, states, provinces, cities, and municipalities, but excluding natural geographical features; and (v) Events (EVENT), encompassing named activities, happenings, and incidents, such as conferences and operations. We deliberately restrict the annotation scheme to these five general entity types for two reasons. First, given the variety of cybersecurity-specific taxonomies, we aim to avoid imposing a particular domain-specific classification scheme, thereby maintaining the general applicability of subsequent analyses. Second, using a common set of general entity types provides a consistent basis for comparing the outputs of different NER approaches without introducing the additional complexity of domain-specific classifications.

LLMs are particularly well suited for NER tasks, because their ability to leverage contextual information enables more accurate entity disambiguation and classification. To avoid relying on a single model and enable comparisons between different approaches, we employ three widely used, open-weight LLMs from different model families to extract named entities from all articles: qwen3.6\footnote{\url{https://huggingface.co/Qwen/Qwen3.6-35B-A3B}}, gemma-4\footnote{\url{https://huggingface.co/google/gemma-4-31B-it}}, and gpt-oss\footnote{\url{https://huggingface.co/openai/gpt-oss-120b}}. We accessed all models through OpenRouter\footnote{\url{https://openrouter.ai}}. Thereby, each model receives the same prompt\footnote{\url{https://github.com/taranis-ai/llm-bot/blob/0.0.5/llm_bot/prompts/ner.txt}}, which specifies the NER task and defines the five aforementioned entity types in detail, followed by the content of the article. Figure~\ref{fig:json-example} illustrates the entities extracted by qwen3.6 from an example article in our data set. Notably, the model identifies ``Google'' as an organization rather than the search engine, illustrating how contextual information can help distinguish between different meanings of the same name.

\subsubsection{Language Identification} \label{language}

Our source selection deliberately includes RSS feeds providing news articles in either English or German. Although some sources originate from countries where other languages are predominantly spoken (cf. Section~\ref{osint}), we manually verified that their feeds provide English-language content. While most sources consistently publish articles in a single language, we notice that a few predominantly German-language sources occasionally also publish articles entirely in English. To account for these variations and facilitate language-specific filtering, we annotate each article with a label indicating the language of its content.

To identify the primary language of each news article, we apply both the language detection library \textit{langdetect}\footnote{\url{https://github.com/Mimino666/langdetect} (version 1.0.9)} and the \textit{GLM-5.3-Flash}\footnote{\url{https://huggingface.co/zai-org/GLM-5.3-Flash}} LLM to its textual content. When both methods identify the same language, we automatically assign the corresponding label; otherwise, we manually review the article to resolve the discrepancy. Most disagreements arise from German-language articles containing substantial passages of English text, such as technical specifications. In these cases, we consider the language of the surrounding text as the primary language of the article. The resulting annotations follow the ISO 639-1\footnote{\url{https://www.loc.gov/standards/iso639-2/php/English_list.php}} standard, using \textit{en} and \textit{de} for English and German, respectively. For example, the \textit{language} attribute in Fig.~\ref{fig:json-example} identifies the illustrated news article as English.

\subsubsection{Extraction of Indicators of Compromise} \label{cve}

News articles reporting on recent cybersecurity incidents or adversary activities often explicitly reference IoCs that are useful for intrusion detection and prevention. For example, IoCs include web domains that are known to belong to malicious actors, mail or IP addresses that have been linked to malicious activities, and hash values of malicious files. A less technical but highly expressive type of IoC are Common Vulnerabilities and Exposures (CVE) identifiers, which uniquely reference publicly disclosed vulnerabilities, allowing security experts to retrieve related information about affected software and versions, vulnerability characteristics, and potential impacts.

To facilitate the use of such IoCs in subsequent analyses, we automatically extract them from the news article content using the Python library \textit{IoC-Finder}\footnote{\url{https://pypi.org/project/ioc-finder/9.4.1/}}. The extracted identifiers and their corresponding type of IoC are stored in the \textit{tags} attribute of each news article, alongside the named entities extracted through LLM-based analysis (cf. Section~\ref{extraction}). For example, Fig.~\ref{fig:json-example} illustrates the correct extraction of CVE-2025-2783, which is mentioned multiple times throughout the article.

\section{Data Set Characteristics} \label{characteristics}

This section examines the distribution of news articles across sources, languages, and publication dates, as well as their main content characteristics.

\subsection{Composition}

\begin{figure}[t]
	\centering
	\includegraphics[width=\columnwidth]{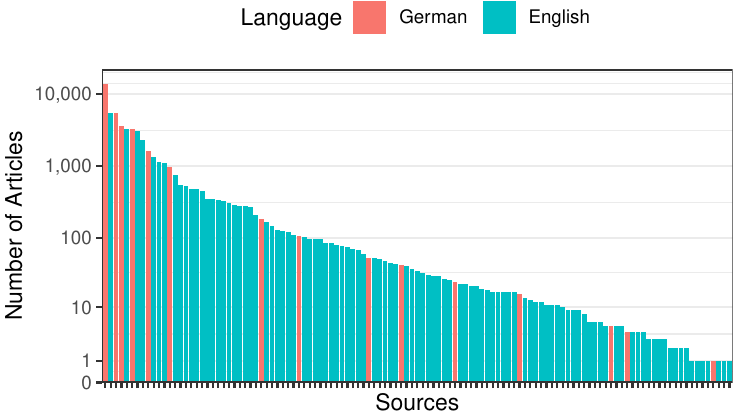}
	\caption{Frequency distribution of news articles across sources.}
	\label{fig:freq}
\end{figure}

\begin{table*}[t]
	\centering
	\footnotesize
	\caption{Top 20 sources by number of articles}
	\label{tab:sources}
	\setlength{\tabcolsep}{5pt}
	\begin{tabular}{lrrrcrrrrr} 
		\toprule
		& Number of & Fraction of & Unique & Dominant & Articles & \multicolumn{4}{c}{Words per Article} \\ 
		Source & Articles & Data Set & Authors & Language & with CVEs & Min. & Median & Q95 & Max. \\
		\midrule
		heise.de & 13,697 & 24.6\% & 600 & German & 3.1\% & 55 & 410 & 1,417 & 190,334 \\
		slashdot.org & 5,480 & 9.8\% & 4 & English & 0.4\% & 75 & 1,155 & 4,460 & 9,526 \\
		borncity.com & 5,438 & 9.8\% & 293 & German & 12.8\% & 36 & 808 & 3,314 & 13,530 \\
		futurezone.at & 3,574 & 6.4\% & 17 & German & 0.1\% & 94 & 381 & 1,222 & 2,635 \\
		hackaday.com & 3,286 & 5.9\% & 29 & English & 0.5\% & 63 & 398 & 1,902 & 8,519 \\
		derstandard.at & 3,281 & 5.9\% & 1 & German & 0.1\% & 36 & 85 & 118 & 178 \\
		zdnet.com/topic/security & 3,038 & 5.5\% & 52 & English & 0.8\% & 110 & 1,118 & 3,155 & 7,129 \\
		helpnetsecurity.com & 2,335 & 4.2\% & 6 & English & 10.3\% & 39 & 553 & 1,322 & 6,250 \\
		heise.de/security & 1,629 & 2.9\% & 82 & German & 39.3\% & 94 & 338 & 723 & 13,187 \\
		securityaffairs.co & 1,342 & 2.4\% & 1 & English & 37.0\% & 70 & 406 & 745 & 1,705 \\
		therecord.media & 1,146 & 2.1\% & 10 & English & 5.9\% & 196 & 489 & 1,040 & 5,046 \\
		reddit.com/r/netsec & 1,100 & 2.0\% & 544 & English & 4.5\% & 31 & 81 & 251 & 1,209 \\
		golem.de/sec & 968 & 1.7\% & 1 & German & 0.0\% & 295 & 295 & 295 & 295 \\
		theintercept.com & 755 & 1.4\% & 121 & English & 0.0\% & 444 & 1,484 & 3,981 & 10,409 \\
		malwarebytes.com & 543 & 1.0\% & 15 & English & 7.4\% & 56 & 597 & 1,107 & 4,082 \\
		TheHackersNews & 536 & 1.0\% & 1 & English & 33.6\% & 187 & 642 & 2,628 & 6,486 \\ 
		isc.sans.edu & 488 & 0.9\% & 1 & English & 11.9\% & 29 & 68 & 1,579 & 6,492 \\
		feedburner.com & 484 & 0.9\% & 10 & English & 8.9\% & 16 & 67 & 219 & 478 \\
		us-cert.cisa.gov & 457 & 0.8\% & 1 & English & 99.8\% & 143 & 707 & 1,699 & 30,958 \\ 
		cxsecurity.com & 354 & 0.6\% & 183 & English & 51.7\% & 29 & 253 & 997 & 3,167 \\
		\bottomrule
	\end{tabular}
\end{table*}

The data set comprises 55,746 news articles collected from 117 distinct sources (cf. Section~\ref{rss}). As illustrated in Figure~\ref{fig:freq}, the distribution of articles across sources is highly skewed, with a small number of sources contributing a large proportion of the data set. 
In particular, 31 sources contribute fewer than ten articles, including eight that contribute only a single article. In contrast, the four most prolific sources collectively account for more than half (50.6\%) of all articles. Table~\ref{tab:sources} provides detailed statistics for the 20 sources with the highest article counts, including their absolute and relative contributions to the data set.

The table also reports the number of unique authors per source. Since news articles may have multiple authors, we use regular expressions to separate author names listed within individual entries before counting them. However, some sources provide only first names rather than identifiable individuals, introducing uncertainty into the resulting counts. The number of unique authors varies considerably across sources, reflecting differences in their publication practices. For instance, online communities typically involve many contributors who publish relatively few articles each, whereas news organizations often rely on smaller groups of journalists who contribute multiple articles. Some sources also report only a single author, because they use a generic attribution rather than individual names; for example, US-CERT consistently lists CISA as the author of its articles.

Although we determine the language of each news article individually (cf. Section~\ref{language}), all sources exhibit either English or German as their dominant language, accounting for at least 99.9\% of their respective articles. Table~\ref{tab:sources} reports the dominant language of the listed sources. Across the entire data set, the language distribution is nearly balanced, with 29,013 articles (52\%) in German and 26,733 (48\%) in English; however, this contrasts with only 15 predominantly German-language sources, compared with 102 English-language sources. This discrepancy arises from the disproportionately high contribution of German-language sources among those with the largest article counts; this is illustrated in Figure~\ref{fig:freq}, where sources are color-coded by their dominant language.

We further analyze the proportion of news articles containing CVE identifiers (cf. Section~\ref{cve}), which we consider as a basic indicator of how strongly individual sources focus on vulnerability-related reporting. As shown in Table~\ref{tab:sources}, the fraction of articles mentioning CVEs varies considerably across sources, ranging from 0\% for The Intercept to 99.8\% for US-CERT. A particularly notable difference can be observed between the general and security-specific feeds of heise.de, where 3.1\% and 39.3\% of articles contain CVE identifiers, respectively.

To characterize the textual content relevant to downstream NLP applications, Table~\ref{tab:sources} also reports the distribution of article lengths across sources. Most news articles contain a few hundred words, with an overall median of 456 words per article. However, several sources exhibit substantial outliers, with individual articles containing tens of thousands of words. With a total of 190,334 words, the longest article is a review of various products\footnote{News article identifier: 8299f533-670e-4029-976b-90318d9b3ebe} that originates from \textit{heise.de}.

\subsection{Temporal Distribution}

\begin{figure}[t]
	\centering
	\includegraphics[width=\columnwidth]{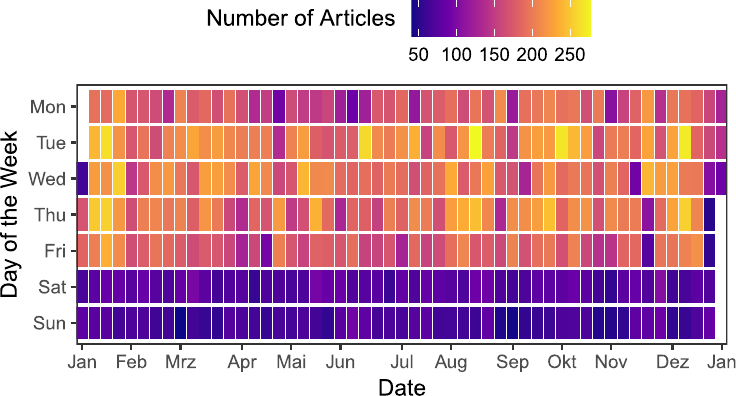}
	\caption{Heatmap of daily news article publication frequencies.}
	\label{fig:calendar}
\end{figure}

To investigate temporal publication patterns, we aggregate the news articles by their publication dates independently of their source. Articles were published on every day throughout the observation period, with daily counts ranging from 41 to 278 and a median of 170 articles. Figure~\ref{fig:calendar} illustrates these daily publication frequencies in a calendar heatmap, revealing a clear difference between weekdays and weekends. Specifically, while all weekend days have fewer than 110 articles, the vast majority (92.3\%) of weekdays are above that limit. We manually check the weekdays with low publication frequencies and find that they largely coincide with public holidays.

\begin{figure}[t]
	\centering
	\includegraphics[width=\columnwidth]{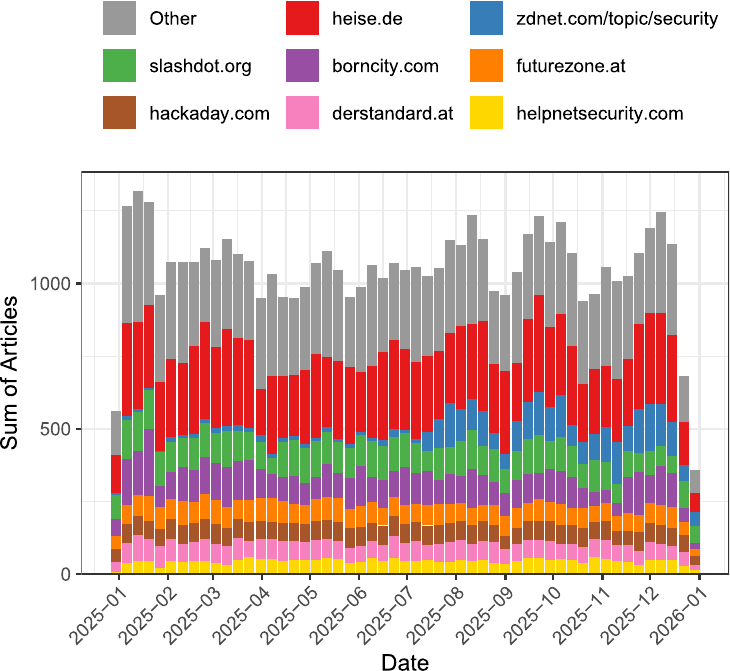}
	\caption{Weekly news article publication frequencies by source.}
	\label{fig:bars}
\end{figure}

Aggregating news articles by week provides a coarser temporal perspective, facilitating the identification of longer-term publication trends. As illustrated in Figure~\ref{fig:bars}, weekly publication frequencies remain relatively stable throughout the observation period, with a median of 1,070 articles and a Median Absolute Deviation (MAD) of 108.2. The first and last weeks contain fewer articles because they are only partially covered by the calendar-year observation period. The second-to-last week also exhibits a lower publication frequency, coinciding with public holidays in many of the countries represented by the sources.

Figure~\ref{fig:bars} further distinguishes the eight sources with the highest article counts using distinct colors, while all remaining sources are grouped under \textit{Other}. The visualization shows that most of these sources maintain relatively stable weekly publication frequencies. A notable exception is \textit{zdnet.com}, whose median weekly publication frequency increases from 13 articles before mid-July to 112 articles thereafter. The underlying cause remains unclear, although changes in the source's RSS feed configuration may have contributed to this increase.

\section{Comparison of NER Approaches} \label{ner}

This section examines the named entities extracted from the news articles using the three LLMs (cf. Sect. \ref{extraction}). We first analyze the frequencies and distributions of extracted entities across models and entity types, followed by an assessment of inter-model agreement in entity identification and classification.

\subsection{Entity Extraction Statistics} \label{statistics}

\begin{table*}[t]
	\centering
	\footnotesize
	\caption{Total and unique numbers of extracted entities across models and entity types}
	\label{tab:freqs}
	\begin{tabular}{lcccccccccc}
		\toprule
		& \multicolumn{2}{c}{PRODUCT} & \multicolumn{2}{c}{ORG} & \multicolumn{2}{c}{PER} & \multicolumn{2}{c}{GPE} & \multicolumn{2}{c}{EVENT} \\
		\cmidrule(lr){2-3}\cmidrule(lr){4-5}\cmidrule(lr){6-7}\cmidrule(lr){8-9}\cmidrule(lr){10-11}
		Model & Total & Unique & Total & Unique & Total & Unique & Total & Unique & Total & Unique \\
		\midrule
		qwen3.6 & 348,303 & 96,732 & 268,685 & 48,406 & 90,685 & 37,637 & 99,134 & 7,424 & 22,337 & 10,558 \\
		gemma-4 & 357,711 & 92,363 & 245,360 & 45,128 & 85,815 & 35,112 & 89,776 & 6,472 & 21,135 &  9,790 \\
		gpt-oss & 261,586 & 74,963 & 223,634 & 41,242 & 70,999 & 30,958 & 76,166 & 5,378 & 18,354 &  7,983 \\
		\bottomrule
	\end{tabular}
\end{table*}

\begin{figure*}[t]
	\centering
	\includegraphics[width=\textwidth]{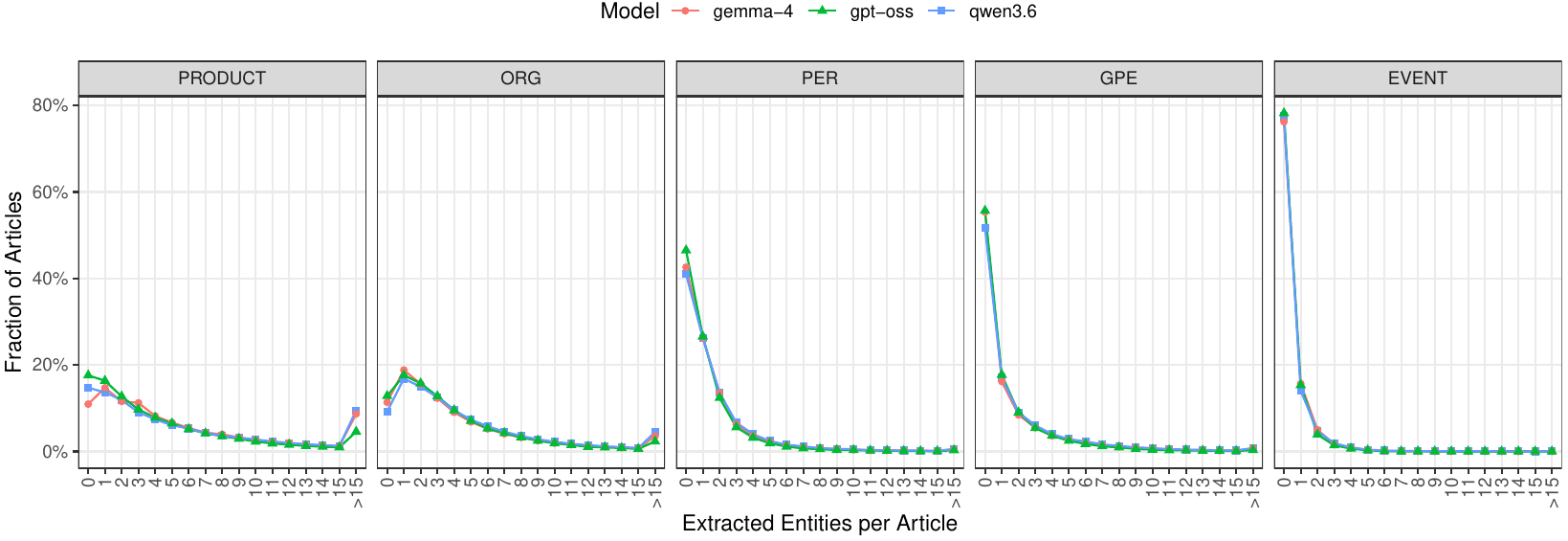}
	\caption{Distribution of news articles by the number of extracted entities by model and entity type.}
	\label{fig:entityfreq}
\end{figure*}

To investigate the frequency of extracted entities, we count each distinct entity occurrence per news article, regardless of how often it appears in the text. Thereby, we first convert all entities to lowercase to eliminate differences in capitalization. Considering the NER results from qwen3.6 as an example, the three most frequently extracted entities and their respective article counts are ``Windows'' (4,305), ``Android'' (3,491), and ``Linux'' (2,882) for PRODUCT; ``Google'' (7,499), ``Microsoft'' (7,327), and ``Apple'' (5,454) for ORG; ``Trump'' (2,257), ``Donald Trump'' (2,156), and ``Elon Musk'' (1,443) for PER; ``USA'' (4,404), ``China'' (4,061), and ``Deutschland'' (3,658) for GPE; and ``Black Friday'' (464), ``iX-Workshop'' (294), and ``Cyber Monday'' (243) for EVENT. We manually confirmed that these entities are also among the most frequent results from the other two models.

These examples appear plausible given the thematic scope of the collected sources, but also illustrate a limitation of the extraction process. For instance, ``Trump'' and ``Donald Trump'' mostly refer to the same person but are extracted as distinct entities. Similarly, language-specific names are not consolidated before computing the entity counts. Consequently, our analyses in this paper rely on case-insensitive exact string matching without further entity canonicalization, meaning that different mentions of the same real-world entity are treated as distinct.

Table~\ref{tab:freqs} summarizes the total and unique entity counts across the five entity types for each model. Total counts reflect the number of articles in which each entity appears, with each entity counted at most once per article, whereas unique counts represent the number of distinct entity strings identified across the entire dataset. The results reveal considerable differences in the prevalence of entity types, with PRODUCT and ORG accounting for the largest shares of extracted entities across all three models. Although qwen3.6 extracts the highest total number of entities and gpt-oss the lowest, the relative distributions across the five entity types remain similar among the models.

We further examine the variation in the number of extracted entities per news article. Figure~\ref{fig:entityfreq} illustrates the distribution of articles by the number of extracted entities for each model and entity type. Approximately 85\%--90\% of articles contain at least one entity of type ORG, with a similar proportion observed for PRODUCT entities. In contrast, between 40\% and 80\% of articles contain no entities of type PER, GPE, or EVENT, depending on the entity type. Across all types, articles containing larger numbers of entities become progressively less frequent, with the three models exhibiting similar distributions of entity counts per article across all types.

\subsection{Inter-Model Agreement} \label{agreement}

{
	\begin{table*}[t]
		\centering
		\caption{Contingency tables for extracted entity types}
		\label{tab:comp}
		\footnotesize
		\begin{subtable}[t]{\textwidth}
			\centering
			\begin{tabular}{@{}llrrrrr|r}
				\toprule
				& & \multicolumn{6}{c}{\textbf{gemma-4}} \\
				\cmidrule(lr){3-8}
				& & PRODUCT & ORG & PER & GPE & EVENT & NONE \\
				\cmidrule{2-8}
				\multirow{6}{*}{\rotatebox{90}{\textbf{qwen3.6}}}
				& PRODUCT & 262,144 &   2,783 &     57 &     49 &  1,052 & 82,218 \\
				& ORG     &  14,248 & 216,668 &    396 &    795 &    404 & 36,174 \\
				& PER     &     115 &     179 & 77,473 &      6 &      1 & 12,911 \\
				& GPE     &     263 &     519 &      2 & 80,746 &     24 & 17,580 \\
				& EVENT   &     796 &     111 &      3 &     20 & 12,203 &  9,204 \\
				\cmidrule{2-8}
				& NONE    &  80,145 &  25,100 &  7,884 &  8,160 &  7,451 &      - \\
				\bottomrule
			\end{tabular}
			\vspace{-0.5mm}
			\caption{Comparison of qwen3.6 and gemma-4.}
			\label{tab:comp1}
		\end{subtable}
		
		\par\medskip
		
		\begin{subtable}[t]{\textwidth}
			\centering
			\begin{tabular}{@{}llrrrrr|r}
				\toprule
				& & \multicolumn{6}{c}{\textbf{gpt-oss}} \\
				\cmidrule(lr){3-8}
				& & PRODUCT & ORG & PER & GPE & EVENT & NONE \\
				\cmidrule{2-8}
				\multirow{6}{*}{\rotatebox{90}{\textbf{qwen3.6}}}
				& PRODUCT & 203,924 &   4,764 &     42 &     73 &    471 & 139,029 \\
				& ORG     &   7,546 & 193,820 &     87 &    614 &    166 &  66,452 \\
				& PER     &      58 &     276 & 65,017 &      0 &      3 &  25,331 \\
				& GPE     &     144 &     680 &      2 & 67,539 &     14 &  30,755 \\
				& EVENT   &     227 &     152 &      0 &     10 & 10,017 &  11,931 \\
				\cmidrule{2-8}
				& NONE    &  49,687 &  23,942 &  5,851 &  7,930 &  7,683 &       - \\
				\bottomrule
			\end{tabular}
			\vspace{-0.5mm}
			\caption{Comparison of qwen3.6 and gpt-oss.}
			\label{tab:comp2}
		\end{subtable}
		
		\par\medskip
		
		\begin{subtable}[t]{\textwidth}
			\centering
			\begin{tabular}{@{}llrrrrr|r}
				\toprule
				& & \multicolumn{6}{c}{\textbf{gpt-oss}} \\
				\cmidrule(lr){3-8}
				& & PRODUCT & ORG & PER & GPE & EVENT & NONE \\
				\cmidrule{2-8}
				\multirow{6}{*}{\rotatebox{90}{\textbf{gemma-4}}}
				& PRODUCT & 209,017 &  10,515 &     52 &     84 &    443 & 137,600 \\
				& ORG     &   3,200 & 186,484 &     58 &    340 &     97 &  55,181 \\
				& PER     &      49 &     314 & 64,895 &      1 &      3 &  20,553 \\
				& GPE     &      33 &     696 &      1 & 65,349 &     11 &  23,686 \\
				& EVENT   &     324 &     318 &      0 &     10 &  9,697 &  10,786 \\
				\cmidrule{2-8}
				& NONE    &  48,963 &  25,307 &  5,993 & 10,382 &  8,103 &       - \\
				\bottomrule
			\end{tabular}
			\vspace{-0.5mm}
			\caption{Comparison of gemma-4 and gpt-oss.}
			\label{tab:comp3}
		\end{subtable}
	\end{table*}
}

\begin{figure}[t]
\centering
\includegraphics[width=\columnwidth]{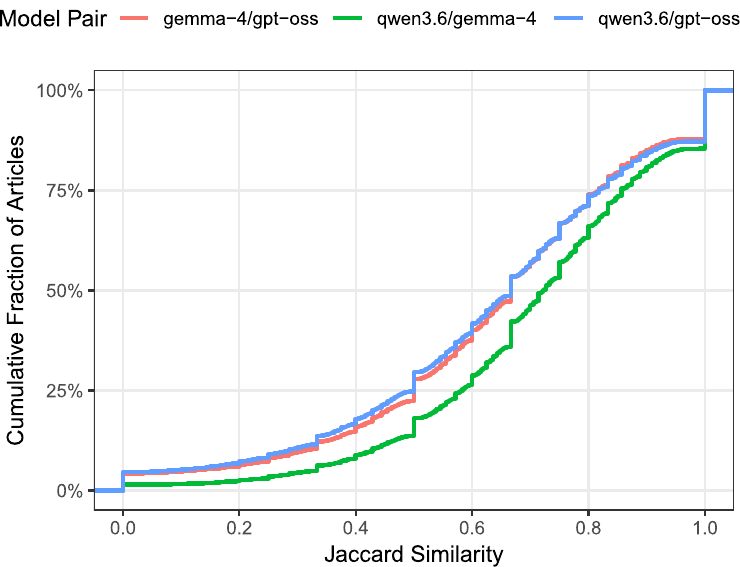}
\caption{Cumulative distribution of article-level Jaccard similarities across model pairs.}
\label{fig:ecdf}
\end{figure}

While the previous section examined differences in entity extraction frequencies, we now compare the outputs of the three models at the level of individual entities. For each pair of models, we determine whether both extract the same entity from a news article and, if so, whether they assign it the same type. Table~\ref{tab:comp} presents contingency matrices for all three model pairs, with diagonal entries representing entities assigned the same type by both models and off-diagonal entries indicating differences in classification. The additional row and column labeled NONE represent entities extracted by only one of the two models but not the other. The results reveal a high degree of agreement in entity classification, with most disagreements occurring between the PRODUCT and ORG types. However, substantially larger differences arise in entity identification, as reflected by the comparatively high counts in the NONE rows and columns.

To quantify the agreement between models, we calculate the Jaccard similarity of their extracted entities and average the results across news articles. Let $A_i$ and $B_i$ denote the sets of typed entities extracted from news article $i$ by models $A$ and $B$, respectively, where $A, B \in \{\text{qwen3.6}, \text{gemma-4}, \text{gpt-oss}\}$. We further define $\mathcal{N}_{AB}$ as the set of news articles for which at least one of the two models extracts an entity, excluding articles where both sets are empty. The average Jaccard similarity is then calculated using Eq.~\ref{eq:jaccard}.

\begin{align}
J(A, B) &= \frac{1}{|\mathcal{N}_{AB}|} \sum_{i \in \mathcal{N}_{AB}} \frac{\left| A_i \cap B_i \right|}{\left| A_i \cup B_i \right|}. \label{eq:jaccard}
\end{align}

When considering only entities identified by both models, the average Jaccard similarities are 0.958 for qwen3.6 and gemma-4, 0.960 for qwen3.6 and gpt-oss, and 0.962 for gemma-4 and gpt-oss. These consistently high scores indicate strong agreement in the classification of jointly identified entities across all three model pairs. However, when also including entities extracted by only one of the two models (i.e., the NONE entries in Table~\ref{tab:comp}), the similarities decrease substantially to 0.705, 0.633, and 0.640, respectively. These results indicate that qwen3.6 and gemma-4 exhibit greater overall agreement than either model paired with gpt-oss. This observation is further supported by Figure~\ref{fig:ecdf}, which illustrates the distribution of article-level Jaccard similarities and reveals consistently higher overlap between qwen3.6 and gemma-4. However, we emphasize that these comparisons measure consistency between model outputs rather than accuracy against a manually validated ground truth. Manual inspection of the NER outputs revealed that gpt-oss occasionally returned only a small dictionary containing terms that do not occur in the corresponding news article; these anomalous outputs may partly explain both the lower number of entities extracted by gpt-oss (cf. Table~\ref{tab:freqs}) and its weaker agreement with the other two models.

\section{Illustrative Analyses of the Data Set} \label{analysis}

This section demonstrates potential applications of the data set through illustrative analyses of vulnerability severity and associated news coverage, geographical distributions, similarity-based clustering of news articles, entity co-occurrences, and temporal trends.

\subsection{Vulnerability Severity and News Coverage} \label{sev}

\begin{figure}[t]
\centering
\includegraphics[width=\columnwidth]{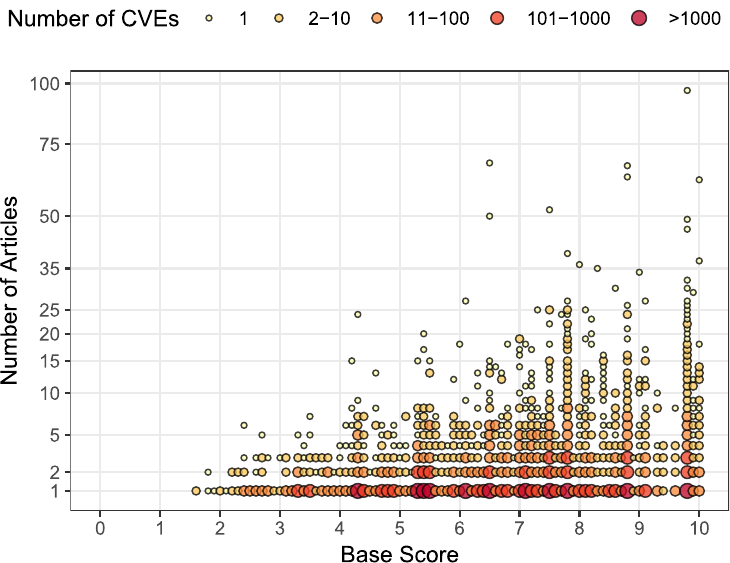}
\caption{Distribution of CVE identifiers by CVSS 3.1 Base Score and frequency of mentions across news articles.}
\label{fig:scores}
\end{figure}

Our analysis of CVE identifiers extracted from the news articles (cf. Section~\ref{cve}) yields a total of 51,111 occurrences corresponding to 36,239 unique CVEs. We query the National Vulnerability Database (NVD)\footnote{\url{https://nvd.nist.gov/}} to retrieve additional vulnerability information, successfully matching 36,181 (99.8\%) of these identifiers. We extract the Common Vulnerability Scoring System (CVSS) Base Score from the matched records, which reflects the exploitability and potential impact of the underlying vulnerabilities; among them, 8,526 (23.6\%) provide CVSS version 4.0 scores, 33,699 (93.1\%) provide CVSS version 3.1 scores, 1,063 (2.9\%) provide CVSS version 3.0 scores, and 4,741 (13.1\%) provide CVSS version 2.0 scores. To avoid mixing different scoring systems, we restrict our investigation to the 33,699 vulnerabilities for which CVSS 3.1 scores are available.

Figure~\ref{fig:scores} illustrates the frequency of CVE mentions across news articles in relation to their CVSS 3.1 Base Scores. The results suggest a tendency for vulnerabilities with higher severity scores to receive more frequent news coverage. Specifically, while 51.5\% of the CVEs have a Base Score of at least 7.0, corresponding to high or critical severity, this proportion increases to 89\% among CVEs mentioned in at least ten distinct news articles. An example is CVE-2025-2783, referenced in the news article shown in Fig.~\ref{fig:json-example}, which has a Base Score of 8.3 and is mentioned in 35 distinct articles. However, the vast majority of CVEs receive considerably less attention, with 83.3\% mentioned in only a single news article, including many vulnerabilities classified as critical.

\subsection{Geographical Distribution of Mentions} \label{geo}

\begin{figure}[t]
\centering
\includegraphics[width=\columnwidth]{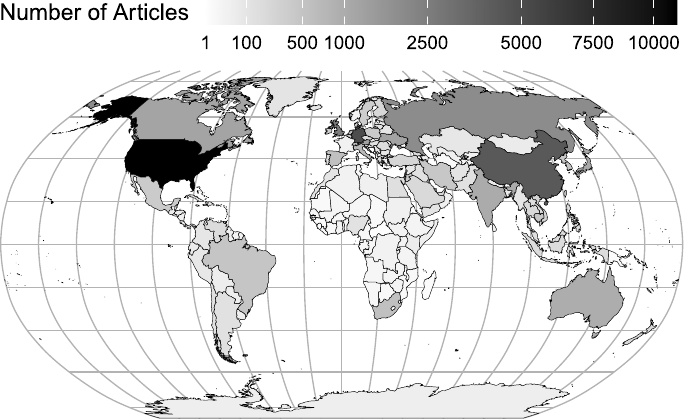}
\caption{Geographical distribution of country mentions across news articles.}
\label{fig:map}
\end{figure}

Geopolitical entities (GPEs) extracted from news articles provide geographical context that can support the interpretation of other information derived through OSINT and CTI analysis. To characterize the geographical distribution of country mentions, we count each country at most once per news article, following the counting approach described in Sect.~\ref{ner}. Unlike the inter-model comparison presented in the earlier sections, we aim to maximize the coverage of identified entities. For this and all analyses in the subsequent sections, we therefore combine the entities extracted by all three NER models to maximize coverage, retaining those identified by only one or two models and resolving conflicting entity type assignments through majority voting. In cases where no majority exists, we apply a fixed priority order of qwen3.6, gemma-4, and gpt-oss, based on their respective numbers of unique extracted entities in descending order (cf. Table \ref{tab:freqs}).

To account for different names referring to the same country, such as ``UK'' and ``Britain'' or ``Deutschland'' and ``Germany'', we normalize country names using the Python libraries \textit{pycountry}\footnote{\url{https://pypi.org/project/pycountry/}} and \textit{babel}\footnote{\url{https://pypi.org/project/babel/}}, supplemented by a custom list of country aliases. Using this strategy, 52.1\% of the extracted GPE occurrences can be mapped to individual countries. Manual inspection of the remaining entities indicates that most refer to cities, regions, or other geographical and geopolitical entities, such as ``European Union''.

Figure~\ref{fig:map} illustrates the geographical distribution of country mentions, with darker colors indicating higher frequencies across news articles. The results show that mentions are predominantly concentrated in North America, Europe, and Asia. The most frequently mentioned countries are the ``United States'' (11,039), ``Germany'' (5,011), ``China'' (4,334), the ``United Kingdom'' (2,603), and ``Russia'' (1,958). The prominence of the United States and Germany is expected given the geographical distribution of the monitored RSS feeds, which include a substantial number of US-based and German-language sources (cf. Sect.~\ref{rss}).

\subsection{News Article Clustering} \label{clustering}

\begin{figure*}[t]
\centering
\includegraphics[width=\textwidth]{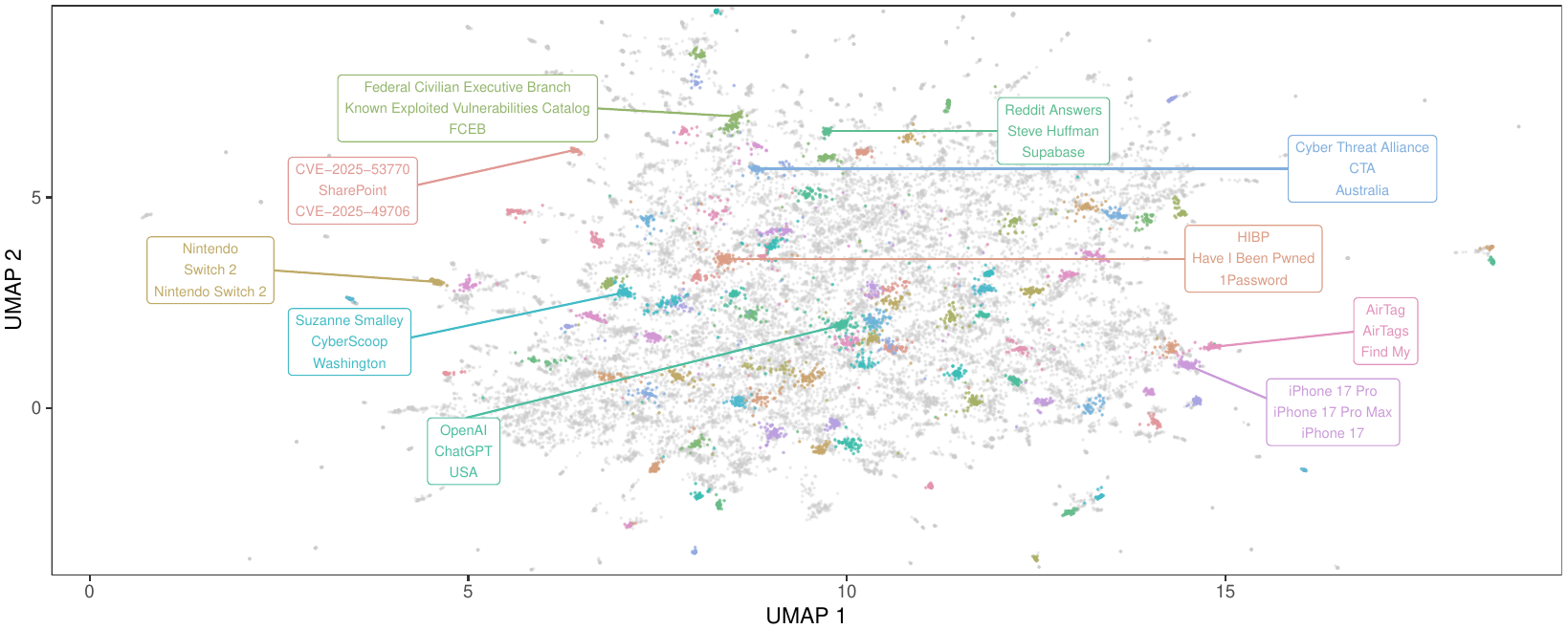}
\caption{Two-dimensional projection of clustered news articles, highlighting the 100 largest clusters and annotating the ten largest clusters with their most representative entities.}
\label{fig:cluster}
\end{figure*}

Cybersecurity news is often covered by multiple sources reporting on the same current topics, such as recently disclosed vulnerabilities or emerging attack campaigns. While these articles frequently contain overlapping information, they may also provide different details or perspectives on the same topic. To obtain a comprehensive understanding, analysts therefore often need to identify and review related articles across multiple sources. Clustering similar news articles can ease this time-consuming task by automatically grouping related reports \cite{skopik2024application}. To illustrate this application, we employ a similarity-based clustering approach using the named entities and IoCs extracted during enrichment (cf. Sect.~\ref{enrichment}). The named entities identified by the three LLMs are combined as described in Sect.~\ref{geo}.

The large number of distinct entities in the data set (cf. Sect.~\ref{statistics}) results in a high-dimensional representation containing many features that contribute little to identifying specific topics. To improve computational efficiency and focus on informative entities, we apply three filtering steps. First, we exclude entities corresponding to the names of the monitored RSS feeds, as these entities are comparatively frequent and thus lead to source-specific rather than topic-specific clustering. Second, we retain only entities occurring in articles from at least three distinct sources to encourage the formation of cross-source clusters. Third, we exclude entities appearing in more than 10\% of all articles, as these are considered too common to effectively distinguish specific topics. These steps reduce the number of distinct entities from 281,738 to 21,047. Since the clustering relies on shared entities, we additionally require each article to contain at least two of the remaining entities, reducing the number of articles from 55,746 to 49,332.

For clustering, we represent each remaining article as a sparse vector based on binary entity occurrences weighted by Inverse Document Frequency (IDF) \cite{escoter2017grouping,kumaran2004text}. This weighting assigns greater importance to entities occurring in fewer articles, making them more influential indicators for topic similarity than frequently mentioned entities. To obtain a suitable representation for clustering, we apply UMAP \cite{mcinnes2018umap} to reduce the vectors to 20 dimensions using cosine distance, 30 nearest neighbors, and a minimum distance of 0.0. We subsequently apply HDBSCAN \cite{campello2013density}, a density-based clustering algorithm that does not require specifying the number of clusters in advance. This procedure identifies 2,039 clusters, while 23,934 articles (48.5\%) remain unassigned.

For visualization, we independently generate a two-dimensional UMAP projection from the original sparse IDF-weighted article vectors, using 15 nearest neighbors and a minimum distance of 0.1. Figure~\ref{fig:cluster} shows the resulting projection of the 25,398 articles assigned to clusters, with each point representing one news article and the 100 largest clusters highlighted in color according to their assignments obtained from the 20-dimensional representation. The ten largest clusters are additionally annotated with the three entities having the highest mean IDF weight across their articles. Most of these clusters are associated with organizations or platforms (Have I Been Pwned, FCEB, CTA, ChatGPT, Reddit, and CyberScoop), while others focus on product lines (Nintendo, iPhone, and AirTag). Among the ten largest clusters, one also focuses on vulnerabilities and attacks involving specific software (SharePoint), illustrating the identification of more narrow cybersecurity topics.

Manual inspection suggests that smaller clusters can provide an even more focused view of individual cybersecurity incidents. An example is the news article shown in Fig.~\ref{fig:json-example}, which belongs to a cluster of six distinct articles from five different sources. Despite their common topic, the articles provide complementary information. For instance, the article from \textit{helpnetsecurity.com}\footnote{News article identifier: 7b885a37-8353-4aa6-907d-a1acbf678ded} describes the discovery and technical details of the vulnerability but does not mention the associated attack campaign, ``Operation ForumTroll''; in contrast, the article from \textit{therecord.media}\footnote{News article identifier: 07b59e1b-6783-4a81-840d-ae56d2851e9d} focuses on the campaign but omits other relevant information, such as the affected software versions; the article from \textit{heise.de}\footnote{News article identifier: 74ca5492-a51c-45e3-877b-0ca2dbad8450} provides practical guidance on updating the affected software while keeping the background on the vulnerability brief. The other articles in this cluster\footnote{News article identifiers: 95c6d7f5-1630-473b-8b9e-a6fc200617b2, e99a0b92-bacb-476f-ab48-81bb59621069, and fe6af582-87f2-4251-995f-7b0551265d68} are published several months later and describe investigations that link the vulnerability to specific attacker groups and malware. This example demonstrates how clustering can bring together complementary information dispersed across different sources and time. Combined with automated summarization, such clusters could help analysts easily obtain a comprehensive understanding of cybersecurity incidents without having to review repetitive information across multiple articles \cite{skopik2024application}.

\subsection{Entity Co-occurrence Network} \label{graph}

\begin{figure*}[t]
\centering
\includegraphics[width=\textwidth]{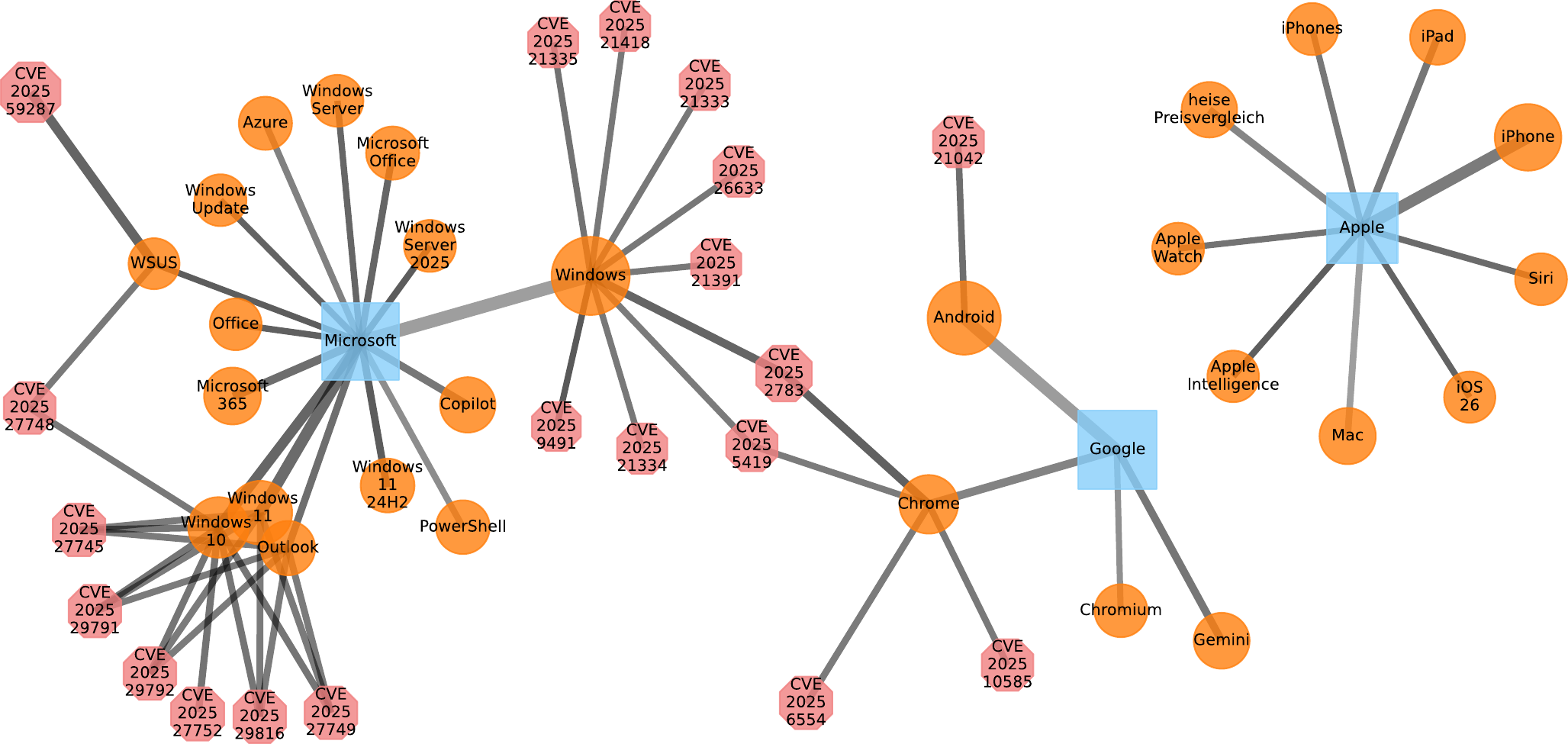}
\caption{Entity co-occurrence graph connecting frequently mentioned organizations, products, and vulnerabilities across news articles.}
\label{fig:entities}
\end{figure*}

Among the entities extracted from the news articles (cf. Sect.~\ref{enrichment}), organizations (ORG), products (PRODUCT), and vulnerability identifiers (CVE) form a particularly relevant combination for cybersecurity analysis: organizations develop or operate products, and these products may be affected by vulnerabilities. Such relationships can be represented in knowledge graphs \cite{cheng2025ctinexus,gao2024threatkg}, which organize entities and their connections to support both visual exploration and automated analysis. Since our enrichment pipeline does not explicitly extract semantic relations between entities, we use co-occurrence within the same news article as a simple indicator for potential association. 

Due to the large number of entities (cf. Sect.~\ref{statistics}) and the many co-occurrences between them, we apply techniques from association rule mining to identify relevant relationships~\cite{agrawal1993mining}. Let $n_x$ denote the number of news articles containing entity $x$ and $n_{x,y}$ denote the number of articles in which entities $x$ and $y$ co-occur. To obtain a manageable number of frequently mentioned entities and their relations, we empirically select thresholds of $n_{\mathrm{ORG},\mathrm{PRODUCT}} \geq 400$ and $n_{\mathrm{PRODUCT},\mathrm{CVE}} \geq 14$. In addition, we measure association strength using confidence, defined as the proportion of articles containing entity $x$ that also contain entity $y$, i.e., $\mathrm{conf}(x \Rightarrow y) = \frac{n_{x,y}}{n_x}$. We require a minimum confidence of $\mathrm{conf}(\mathrm{PRODUCT} \Rightarrow \mathrm{ORG}) \geq 0.5$ for organization--product associations and $\mathrm{conf}(\mathrm{CVE} \Rightarrow \mathrm{PRODUCT}) \geq 0.75$ for product--vulnerability associations. No additional thresholds are imposed on organizations; instead, we include only those connected to at least one product satisfying the aforementioned criteria.

Figure~\ref{fig:entities} illustrates the resulting co-occurrence network, comprising organizations (blue squares), products (orange circles), and CVE identifiers (red octagons). Node sizes represent entity frequencies across news articles ($n_x$), while edge widths indicate co-occurrence frequencies ($n_{x,y}$) and edge opacity reflects association strength ($\mathrm{conf}(x \Rightarrow y)$). The visualization demonstrates how simple association rules can reveal connections between organizations, products, and potentially related vulnerabilities based on their co-occurrence in news articles. Notably, several CVE identifiers are associated with multiple products. One example is CVE-2025-2783, which concerns a vulnerability in the Chrome browser on Windows as detailed in our example news item (cf. Fig. \ref{fig:json-example}). Accordingly, this CVE forms a connection between the two affected products in the network graph. Figure~\ref{fig:entities} also illustrates the limitation that different textual representations of semantically equivalent entities are treated as distinct (cf. Sect.~\ref{ner}), as exemplified by ``iPhone'' and ``iPhones'' recognized as separate products.

\subsection{Temporal Burst Analysis} \label{episode}

\begin{figure*}[t]
\begin{subfigure}[t]{0.48\textwidth}
\centering
\includegraphics[width=\linewidth]{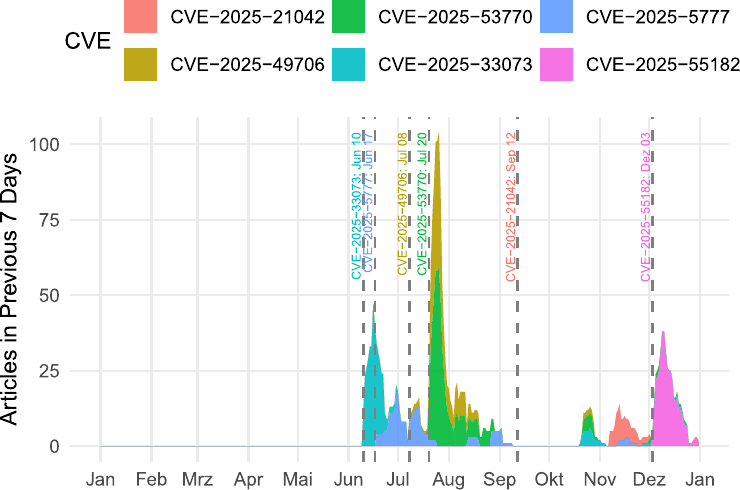}
\caption{CVE identifiers.}
\label{fig:sub3}
\end{subfigure}
\hfill
\begin{subfigure}[t]{0.48\textwidth}
\centering
\includegraphics[width=\linewidth]{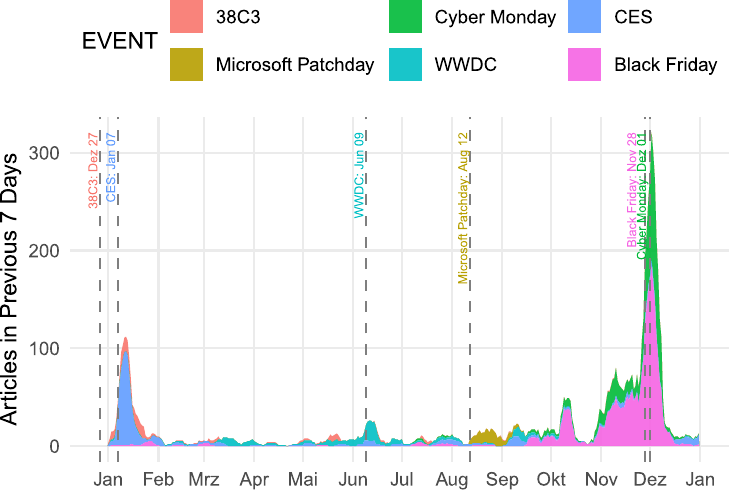}
\caption{Event entities.}
\label{fig:sub4}
\end{subfigure}
\caption{Selected burst episodes in news coverage with corresponding real-world reference dates.}
\label{fig:overview}
\end{figure*}

Cybersecurity incidents, vulnerability disclosures, and other relevant events can trigger increased news coverage, resulting in temporal bursts of articles mentioning related entities. Identifying such bursts can help analysts recognize emerging topics, prioritize relevant information, and track changes in cybersecurity reporting over time \cite{hughes2020detecting}. To investigate these patterns in our data set, we apply a heuristic approach for detecting and ranking burst episodes. Specifically, we use a seven-day rolling window to identify periods of unusually high entity prevalence in news articles. Let $N_{e,d}$ denote the number of articles mentioning entity $e$ within the seven-day window ending on day $d$, and let $N_d$ denote the total number of articles published within the same window, we define the prevalence of entity $e$ on day $d$ as $p_{e,d} = \frac{N_{e,d}}{N_d}$. To quantify deviations from typical prevalence, we calculate a burst score $B_{e,d}$ based on the difference between $p_{e,d}$ and the median of the daily prevalence values $p_e$ for entity $e$, normalized by their median absolute deviation (MAD)~\cite{leys2013detecting}, as defined in Eq.~\ref{burst}.

\begin{equation}
B_{e,d} = \frac{p_{e,d} - \operatorname{median}(p_e)}{\operatorname{MAD}(p_e)} \label{burst}
\end{equation}

If $\operatorname{MAD}(p_e) = 0$, we set $B_{e,d} = 0$. We identify burst days using empirically selected thresholds of $B_{e,d} \geq 2$ and $N_{e,d} \geq 20$, requiring both an elevated burst score and at least 20 articles mentioning the entity within the seven-day window. Consecutive burst days are grouped into episodes, allowing gaps of at most one day. We then rank each episode $k$ using the score $S_k$ defined in Eq.~\ref{score}, which combines the maximum burst score $B_k^{\max}$ observed during the episode, its article count $A_k$, and its duration $D_k$ in days.

\begin{equation}
S_k = \log(1 + B_k^{\max}) \cdot \log(1 + A_k) \cdot \sqrt{\frac{D_k}{7}} \label{score}
\end{equation}

Figure~\ref{fig:sub3} shows the seven-day rolling article counts for the six highest-ranked burst episodes involving CVE identifiers, with dashed lines indicating their publication dates as recorded in the NVD. For most of these CVEs, news coverage increases shortly after publication and subsequently declines over several days or weeks. An exception is CVE-2025-21042, which first appears in the news articles several weeks after its NVD publication date. Manual investigation indicates that the vulnerability only attracted media attention after researchers published a report linking it to a spyware campaign. 

Figure~\ref{fig:sub4} presents the six highest-ranked burst episodes for EVENT entities, including conferences (38C3, WWDC, and CES), shopping events (Black Friday and Cyber Monday), and scheduled software updates (Microsoft Patchday). The dashed lines indicate the actual event dates or the starting date for multi-day events. While these episodes also show increased news coverage around their respective event dates, a difference to the CVE examples is that events are known in advance and therefore often receive news coverage even before they occur.

\section{Discussion} \label{discussion}

The AIT OSINT 2025 data set presented in this paper complements existing CTI-focused collections by providing 55,746 news articles collected over an entire calendar year (cf. Sect.~\ref{related}). Its monitored RSS feeds cover a diverse range of sources, including news outlets, researchers and research centers, online communities, commercial and technical organizations, and government agencies, with an international geographical distribution (cf. Sect.~\ref{rss}). Combined with the inclusion of both German- and English-language articles, this diversity supports investigations of differences in cybersecurity reporting across languages and sources, including potential media biases \cite{rahman2025art,sufi2025new}.

As discussed in Sect.~\ref{characteristics}, the distribution of news articles across sources is highly imbalanced, with the most prolific source, \textit{heise.de}, contributing almost 25\% of the entire data set and also covering many topics beyond cybersecurity. However, due to the fact that distinguishing cybersecurity-relevant articles from broader technology reporting is non-trivial \cite{hamzic2025cybersecurity}, we chose to release the entire collected data set without any filtering, preserving its diversity and allowing researchers to apply their own relevance criteria. We recommend against excluding general-purpose sources entirely when using this data set, as they may still contribute substantial cybersecurity-related content. For example, 418 news articles (3.1\%) from \textit{heise.de} mention one or more CVE identifiers and are thus clearly relevant to cybersecurity; this number of articles exceeds the total article count of any source outside the top 20 (cf. Table~\ref{tab:sources}). For applications requiring a stronger cybersecurity focus, we recommend to apply filters based on topic classification or relevance scoring before conducting further analyses. This may also help to reduce the prominence of frequently extracted entities with limited relevance to cybersecurity in a given context, such as ``Black Friday'' (cf. Sect.~\ref{statistics}).

In addition to source imbalance, we identified news articles with identical titles and content but different author information, which were therefore not removed during deduplication (cf. Sect.~\ref{collection}). The largest number of such duplicates occurs in the \textit{borncity.com} feed, with 1,169 redundant records (21.5\% of its articles). Across the entire data set, we identified 1,416 duplicate records (2.54\%) originating from the same source. We also observed cross-source overlap, particularly between \textit{heise.de} and its security-focused counterpart \textit{heise.de/security}, where 1,016 articles have identical titles and content, corresponding to 7.4\% and 62.4\% of their respective contributions. Only three additional cross-source duplicates were identified across the remaining feeds.

Another issue detected during our analysis concerns errors in article content retrieval. For example, all articles collected from the monitored \textit{golem.de} feed contain the same message in their content fields, although their titles and URLs appear to have been retrieved correctly. We retained these records to preserve the collected metadata, but their article bodies are unsuitable for content-based NLP analyses. Researchers should therefore consider these source-specific issues when selecting subsets of the data set for particular applications.

As described in Sect.~\ref{extraction}, the data set includes named entities extracted by three distinct LLMs, providing a starting point for further analyses. However, these automatically generated annotations should not be treated as manually validated ground truth, as provided by some other, typically smaller, data sets \cite{hamzic2025cybersecurity,satyapanich2020casie,ahmed2021cybersecurity,lange2024annoctr}. Although our inter-model comparison (cf. Sect.~\ref{ner}) reveals high agreement on entity types for jointly extracted entity strings and good agreement on which entities are extracted, these measures characterize consistency between models rather than extraction accuracy. We therefore consider the manual annotation of a subset of the data set by multiple domain experts a valuable extension of our data set. Such annotations would enable accuracy-based evaluations of the models and allow variations in their outputs (cf. Sect.~\ref{agreement}) to be compared with those observed among human annotators.

Another useful extension would be to enrich the data set with automatically extracted cybersecurity-specific entity types and semantic relationships, complementing the general-purpose entity types already provided (cf. Sect.~\ref{extraction}). For example, the ORG entity type alone does not distinguish between adversaries and attack victims, and the PRODUCT type may represent both attack tools and targeted technologies. Moreover, extraction of semantic relationships could support more accurate representations of connections between entities than the co-occurrence approach demonstrated in Sect.~\ref{graph}, since entities may co-occur incidentally, particularly in articles discussing multiple unrelated topics or technologies. Combining such fine-grained semantic roles and relationships could support more detailed analyses of attack campaigns, including their targets and geographical context (cf. Sect.~\ref{geo}). Thereby, entity name canonicalization, potentially supported by LLMs, could help resolve different textual representations of semantically equivalent entities, an issue encountered throughout our analyses (cf. Sects.~\ref{statistics}, \ref{geo}, and \ref{graph}).

\section{Conclusion} \label{conclusion}

In this paper, we present AIT OSINT 2025, a publicly available data set of cybersecurity news articles enriched with automatically extracted information. Our comparison of three open-weight LLMs for NER reveals high agreement on entity types for jointly extracted entities and good, albeit lower, agreement on which entities are identified. Through illustrative analyses of article similarities, entity co-occurrences, and temporal patterns, we demonstrate the applicability of the data set for automated OSINT and CTI analysis. Our results suggest opportunities for further applications, including knowledge graph construction, the consolidation of related news articles through clustering and summarization, and the identification of emerging trends in cybersecurity reporting. Future work could build on these capabilities through cybersecurity-specific entity and relation extraction as well as improved entity canonicalization.

\backmatter








\section*{Declarations}

\subsection*{Availability of data and materials}

The data set supporting the conclusions of this article,
AIT OSINT 2025 \cite{woisetschlager_2026_23397186}, is available in our Zenodo repository at
\url{https://doi.org/10.5281/zenodo.23397185}.
All news articles included in the data set originate from
publicly accessible sources and were collected for scientific
research purposes, with references to the original sources
retained.

\subsection*{Competing interests}

The authors declare that they have no competing interests.

\subsection*{Funding}

Funded by the European Union under the Horizon Europe Research and Innovation programme (GA no. 101168144 - MIRANDA). Views and opinions expressed are however those of the author(s) only and do not necessarily reflect those of the European Union or the European Commission. Neither the European Union nor the granting authority can be held responsible for them.

\subsection*{Authors' contributions}

ML: Conceptualization, Formal Analysis, Funding Acquisition, Investigation, Methodology, Project Administration, Supervision, Validation, Visualization, Writing -- Original Draft Preparation.
EW: Conceptualization, Data Curation, Formal Analysis, Investigation, Validation.
PL: Data Curation, Resources, Software.
LL: Data Curation, Resources, Software.
BA: Resources, Software.
FS: Funding Acquisition, Supervision.
MW: Funding Acquisition, Supervision.
All authors read and approved the final manuscript.

\subsection*{Acknowledgements}

The authors thank the Austrian Computer Emergency
Response Team (CERT.at) for providing the list of
RSS feeds used for the collection of the data set.

\bibliography{sn-bibliography}

@article{leys2013detecting,
  title={Detecting outliers: Do not use standard deviation around the mean, use absolute deviation around the median},
  author={Leys, Christophe and Ley, Christophe and Klein, Olivier and Bernard, Philippe and Licata, Laurent},
  journal={Journal of Experimental Social Psychology},
  volume={49},
  number={4},
  pages={764--766},
  year={2013},
  publisher={Elsevier}
}

@inproceedings{skopik2024application,
  title={On the application of natural language processing for advanced {OSINT} analysis in cyber defence},
  author={Skopik, Florian and Akhras, Benjamin and Woisetschl{\"a}ger, Elisabeth and Andresel, Medina and Wurzenberger, Markus and Landauer, Max},
  booktitle={Proceedings of the International Conference on Availability, Reliability and Security},
  pages={1--10},
  year={2024}
}

@inproceedings{woisetschlager2025sc4osint,
  title={{SC4OSINT}: A Story Clustering Approach to Optimize {OSINT} Analysis},
  author={Woisetschl{\"a}ger, Elisabeth and Andresel, Medina and Skopik, Florian and Akhras, Benjamin and Leitmann, Peter and Landauer, Max and Wurzenberger, Markus and Schindler, Alexander},
  booktitle={Proceedings of the International Conference on Availability, Reliability and Security},
  pages={5--24},
  year={2025},
  organization={Springer}
}

@inproceedings{cheng2025ctinexus,
  title={{CTINexus}: Automatic Cyber Threat Intelligence Knowledge Graph Construction Using Large Language Models},
  author={Cheng, Yutong and Bajaber, Osama and Tsegai, Saimon Amanuel and Song, Dawn and Gao, Peng},
  booktitle={Proceedings of the European Symposium on Security and Privacy},
  pages={923--938},
  year={2025},
  organization={IEEE}
}

@inproceedings{gao2024threatkg,
  title={{ThreatKG}: An {AI}-Powered System for Automated Open-Source Cyber Threat Intelligence Gathering and Management},
  author = {Gao, Peng and Liu, Xiaoyuan and Choi, Edward and Ma, Sibo and Yang, Xinyu and Song, Dawn},
  booktitle={Proceedings of the Workshop on Large AI Systems and Models with Privacy and Safety Analysis},
  pages={1--12},
  numpages = {12},
  year = {2024},
  organization={ACM}
}

@misc{ahmed2021cybersecurity,
  author    = {Ahmed, Md Faisal and Anwar, Md. Tawhid and Tanvir, Sifat and Saha, Ramkrishna and Shoumo, Syed Zamil Hasan and Hossain, Md Sabbir and Rasel, Annajiat Alim},
  title     = {Cybersecurity News Article Dataset},
  year      = {2021},
  publisher = {Mendeley Data},
  version   = {V1},
  doi       = {10.17632/n7ntwwrtn5.1}
}

@inproceedings{satyapanich2020casie,
  title={{CASIE}: Extracting cybersecurity event information from text},
  author={Satyapanich, Taneeya and Ferraro, Francis and Finin, Tim},
  booktitle={Proceedings of the Conference on Artificial Intelligence},
  volume={34},
  number={05},
  pages={8749--8757},
  year={2020}
}

@inproceedings{lange2024annoctr,
  title={{AnnoCTR}: A dataset for detecting and linking entities, tactics, and techniques in cyber threat reports},
  author={Lange, Lukas and M{\"u}ller, Marc and Torbati, Ghazaleh Haratinezhad and Milchevski, Dragan and Grau, Patrick and Pujari, Subhash Chandra and Friedrich, Annemarie},
  booktitle={Proceedings of the Joint International Conference on Computational Linguistics, Language Resources and Evaluation},
  pages={1147--1160},
  year={2024}
}

@inproceedings{liao2016acing,
  title={Acing the {IoC} game: Toward automatic discovery and analysis of open-source cyber threat intelligence},
  author={Liao, Xiaojing and Yuan, Kan and Wang, XiaoFeng and Li, Zhou and Xing, Luyi and Beyah, Raheem},
  booktitle={Proceedings of the Conference on Computer and Communications Security},
  pages={755--766},
  year={2016},
  organization={ACM}
}

@article{saeed2021automated,
  title={An automated system to predict popular cybersecurity news using document embeddings},
  author={Saeed, Ramsha and Rubab, Saddaf and Asif, Sara and Khan, Malik M and Murtaza, Saeed and Kadry, Seifedine and Nam, Yunyoung and Khan, Muhammad Attique},
  journal={Computer Modeling in Engineering \& Sciences},
  volume={127},
  number={2},
  pages={533--547},
  year={2021},
  publisher={Tech Science Press}
}

@article{saeed2022framework,
  title={A framework to predict early news popularity using deep temporal propagation patterns},
  author={Saeed, Ramsha and Abbas, Haider and Asif, Sara and Rubab, Saddaf and Khan, Malik M and Iltaf, Naima and Mussiraliyeva, Shynar},
  journal={Expert Systems with Applications},
  volume={195},
  pages={116496},
  year={2022},
  publisher={Elsevier}
}

@article{peng2024ctisum,
  title={{CTISum}: A new benchmark dataset for cyber threat intelligence summarization},
  author={Peng, Wei and Ding, Junmei and Wang, Wei and Cui, Lei and Cai, Wei and Hao, Zhiyu and Yun, Xiaochun},
  journal={arXiv preprint arXiv:2408.06576},
  year={2024}
}

@misc{yilmaz2025notifycyber,
  author       = {Yilmaz, Mehmet and Eck, Dylan},
  title        = {{Notify Cyber}: A Cybersecurity News Aggregator},
  year         = {2025},
  note         = {Open-source Cybersecurity News Aggregation Platform and Dataset. Accessed: 2026-10-16},
  url          = {https://github.com/eandf/notify-cyber}
}

@inproceedings{hamzic2025cybersecurity,
  title={Cybersecurity Text Classification: Challenging the Perceived Superiority of {LLMs} Over Conventional Machine Learning},
  author={Hamzic, Dzenan and Wurzenberger, Markus and Skopik, Florian and Landauer, Max and Linauer, Lukas and Rauber, Andreas},
  booktitle={Proceedings of the International Conference on Big Data},
  pages={1404--1411},
  year={2025},
  organization={IEEE}
}

@article{sufi2025new,
  title={A new computational method for quantification and analysis of media bias in cybersecurity reporting},
  author={Sufi, Fahim K},
  journal={Transactions on Computational Social Systems},
  volume={12},
  number={6},
  pages={4561--4570},
  year={2025},
  publisher={IEEE}
}

@article{sufi2025mathematical,
  title={Mathematical modeling and clustering framework for cyber threat analysis across industries},
  author={Sufi, Fahim and Alsulami, Musleh},
  journal={Mathematics},
  volume={13},
  number={4},
  pages={655},
  year={2025},
  publisher={MDPI}
}

@inproceedings{escoter2017grouping,
  title={Grouping business news stories based on salience of named entities},
  author={Escoter, Lloren{\c{c}} and Pivovarova, Lidia and Du, Mian and Katinskaia, Anisia and Yangarber, Roman},
  booktitle={Proceedings of the Conference of the European Chapter of the Association for Computational Linguistics},
  pages={1096--1106},
  year={2017}
}

@inproceedings{sang2003introduction,
  title={Introduction to the {CoNLL}-2003 shared task: Language-independent named entity recognition},
  author={Sang, Erik Tjong Kim and De Meulder, Fien},
  booktitle={Proceedings of the Conference on Natural Language Learning},
  pages={142--147},
  year={2003}
}

@misc{woisetschlager_2026_23397186,
  author       = {Woisetschläger, Elisabeth and
                  Leitmann, Peter and
                  Linauer, Lukas and
                  Akhras, Benjamin and
                  Skopik, Florian and
                  Landauer, Max and
                  Wurzenberger, Markus},
  title        = {AIT OSINT 2025 Data Set},
  month        = oct,
  year         = 2026,
  publisher    = {Zenodo},
  version      = {v1.0},
  doi          = {10.5281/zenodo.23397186},
  url          = {https://doi.org/10.5281/zenodo.23397186},
}

@inproceedings{campello2013density,
  title={Density-based clustering based on hierarchical density estimates},
  author={Campello, Ricardo JGB and Moulavi, Davoud and Sander, J{\"o}rg},
  booktitle={Proceedings of the Pacific-Asia Conference on Knowledge Discovery and Data Mining},
  pages={160--172},
  year={2013},
  organization={Springer}
}

@article{mcinnes2018umap,
  title={{UMAP}: Uniform manifold approximation and projection for dimension reduction},
  author={McInnes, Leland and Healy, John and Melville, James},
  journal={arXiv preprint arXiv:1802.03426},
  year={2018}
}

@inproceedings{kumaran2004text,
  title={Text classification and named entities for new event detection},
  author={Kumaran, Giridhar and Allan, James},
  booktitle={Proceedings of the Annual International Conference on Research and Development in Information Retrieval},
  pages={297--304},
  year={2004},
  organization={ACM}
}

@article{habibzadeh2026large,
  title={Large language models for security operations centers: A comprehensive survey},
  author={Habibzadeh, Ali and Feyzi, Farid and Atani, Reza Ebrahimi},
  journal={Journal of Electrical and Computer Engineering},
  volume={2026},
  number={1},
  pages={3383674},
  year={2026},
  publisher={Wiley Online Library}
}

@article{rahman2025art,
  title={The art of open source intelligence ({OSINT}): Addressing cybercrime, opportunities, and challenges},
  author={Rahman, MD},
  journal={SSRN},
  year={2025}
}

@article{browne2024systematic,
  title={A systematic review on research utilising artificial intelligence for open source intelligence ({OSINT}) applications},
  author={Browne, Thomas Oakley and Abedin, Mohammad and Chowdhury, Mohammad Jabed Morshed},
  journal={International Journal of Information Security},
  volume={23},
  number={4},
  pages={2911--2938},
  year={2024},
  publisher={Springer}
}

@techreport{williams2018defining,
  author      = {Heather J. Williams and Ilana Blum},
  title       = {Defining Second Generation Open Source Intelligence ({OSINT}) for the Defense Enterprise},
  institution = {RAND Corporation},
  year        = {2018},
  number      = {RR-1964},
  isbn        = {978-0-8330-9883-2}
}

@article{srinivas2025ai,
  title={{AI-augmented SOC}: A survey of {LLMs} and agents for security automation},
  author={Srinivas, Siddhant and Kirk, Brandon and Zendejas, Julissa and Espino, Michael and Boskovich, Matthew and Bari, Abdul and Dajani, Khalil and Alzahrani, Nabeel},
  journal={Journal of Cybersecurity and Privacy},
  volume={5},
  number={4},
  pages={95},
  year={2025},
  publisher={MDPI}
}

@misc{aptnotes,
  author       = {Bandla, Kiran},
  title        = {{APTnotes}: A Collection of APT Reports},
  howpublished = {\url{https://github.com/aptnotes/data}},
  note         = {{GitHub} repository. Accessed: 2026-10-23},
  year = {2024}
}

@misc{cybermonitor,
  author       = {Chang, Ziv},
  title        = {{APT \& CyberCriminal Campaign Collection}},
  howpublished = {\url{https://github.com/CyberMonitor/APT_CyberCriminal_Campagin_Collections}},
  note         = {{GitHub} repository. Accessed: 2026-10-23},
  year = {2024}
}

@article{caballero2023rise,
  title={The rise of {GoodFATR}: A novel accuracy comparison methodology for indicator extraction tools},
  author={Caballero, Juan and Gomez, Gibran and Matic, Srdjan and S{\'a}nchez, Gustavo and Sebasti{\'a}n, Silvia and Villaca{\~n}as, Arturo},
  journal={Future Generation Computer Systems},
  volume={144},
  pages={74--89},
  year={2023},
  publisher={Elsevier}
}

@article{shafee2025evaluation,
  title={Evaluation of {LLM}-based chatbots for {OSINT}-based Cyber Threat Awareness},
  author={Shafee, Samaneh and Bessani, Alysson and Ferreira, Pedro M},
  journal={Expert Systems with Applications},
  volume={261},
  pages={125509},
  year={2025},
  publisher={Elsevier}
}

@article{li2020survey,
  title={A survey on deep learning for named entity recognition},
  author={Li, Jing and Sun, Aixin and Han, Jianglei and Li, Chenliang},
  journal={Transactions on Knowledge and Data Engineering},
  volume={34},
  number={1},
  pages={50--70},
  year={2020},
  publisher={IEEE}
}

@inproceedings{agrawal1993mining,
  title={Mining association rules between sets of items in large databases},
  author={Agrawal, Rakesh and Imieli{\'n}ski, Tomasz and Swami, Arun},
  booktitle={Proceedings of the International Conference on Management of Data},
  pages={207--216},
  year={1993}
}

@inproceedings{hughes2020detecting,
  title={Detecting trending terms in cybersecurity forum discussions},
  author={Hughes, Jack and Aycock, Seth and Caines, Andrew and Buttery, Paula and Hutchings, Alice},
  booktitle={Proceedings of the Workshop on Noisy User-generated Text},
  pages={107--115},
  year={2020}
}

\end{document}